\documentclass[aps,prd,twocolumn,eqsecnum,longbibliography,
nofootinbib,showkeys]{revtex4-2}
\usepackage{graphicx,epsfig,color}
\usepackage{bm}
\newcommand{\bc}{\begin{center}}
\newcommand{\ec}{\end{center}}
\newcommand{\be}{\begin{equation}}
\newcommand{\ee}{\end{equation}}
\newcommand{\bea}{\begin{eqnarray}}
\newcommand{\eea}{\end{eqnarray}}
\newcommand{\ba}{\begin{array}}
\newcommand{\ea}{\end{array}}
\newcommand{\lb}{\label}
\newcommand{\rf}{\ref}
\newcommand{\bfg}{\begin{figure}[htbp]}
\newcommand{\efg}{\end{figure}}

\begin{document}

\title{Meson scattering and tetraquarks in two-dimensional QCD. II.\\
General case of flavors}  


\author{Hagop Sazdjian}
\email[]{hagop.sazdjian@ijclab.in2p3.fr}
\affiliation{Universit\'e Paris-Saclay, CNRS/IN2P3, IJCLab, 91405
Orsay, France}



\begin{abstract}
Properties of meson-meson scattering amplitudes and the related
problem of tetraquark bound states are studied in the framework
of two-dimensional QCD at leading orders of the large-$N_c^{}$
expansion, extending an earlier approach with four different
quark flavors to the cases of hidden and doubly-open flavors.
The finiteness of the on-mass-shell scattering amplitudes is
established using an infrared regulator cutoff in the gluon
propagator that is sent to zero at a final stage.
The theory reduces to an effective theory of mesons,
interacting with contact terms and meson exchanges, whose coefficients
are calculable in terms of the meson wave functions.
The analysis involves a coupled-channel formalism between direct
and recombination (quark-exchange) channels.
It is shown that in the case of four different quark flavors the
finite contact terms of the direct channels are strictly zero.
In the case of hidden flavors, new diagrams of order $1/N_c^{}$
appear in one of the direct channels. The tetraquark bound
state properties are dominated, in general, by the
recombination-channel contributions.
\end{abstract}


\maketitle

\section{Introduction} \lb{s1}

In a recent work \cite{Sazdjian:2025mqg}, we have studied, in the
framework of two-dimensional QCD in the large-$N_c^{}$ limit
\cite{'tHooft:1973jz,'tHooft:1974hx,Callan:1975ps, Einhorn:1976uz,
Einhorn:1976ax,Witten:1979kh,Coleman:1985rnk}, the problem of
four-body systems, made of two quarks and two antiquarks, with
four different flavors. Integral equations have been obtained for
the four-body Green's functions and the related meson scattering
amplitudes. While infrared diverging factors are present in most of
Feynman diagrams, it has been shown, to order $N_c^{-2}$, that the
meson-meson scattering amplitudes are finite and the corresponding
meson interactions reduce to effective contact-type interactions.
The structure of the finite quantities allows the unitarization of
the scattering amplitudes, obtaining through them a bound-state
equation for tetraquarks. The presence of four different quark
flavors  for the above study requires consideration of
coupled equations between ``direct channels'' and ``recombination
channels'', the latter involving quark exchanges. It turns out that
the scattering amplitudes are dominated by the recombination-channel
amplitudes, which are of leading order $1/N_c^{}$, in comparison 
with the direct channel amplitudes, which are of order $1/N_c^2$.
\par
The aim of the present work is threefold.
\par
i) \textit{Evaluation with precision of the finite quantities
resulting in the direct channels, left undetermined in}
\cite{Sazdjian:2025mqg}.
While the finiteness of the direct-channel scattering amplitudes
was established in \cite{Sazdjian:2025mqg}, their precise value
was not specified, due in part to the large number of contributing
diagrams, of the order of several dozens, and in another part to
the fact that their global order in $N_c^{}$ being $1/N_c^2$, their
contribution was expected to be less important than that of the
recombination diagrams, that are of order $1/N_c$. To streamline
the answer, we have completed the evaluation of the finite part
coming from the direct channel contact term of the case of four
different flavors. The result is strikingly simple: it is equal
to zero.
This result seems to be peculiar to two dimensions, since here
no physical (transverse) gluons are available to produce
massive glueballs whose exchange might produce the effective
contact terms.
\par
ii) \textit{Evaluation of contributions of gluon-crossed diagrams
in diquark systems}.
Gluon-crossed diagrams are generally neglected in the studies of
quark-antiquark systems, belonging there to the class of nonplanar
diagrams and contributing only to subleading orders in the $1/N_c^{}$
expansion. However, their topology changes when they are included
in diquark systems; they become planar and thus contribute to
leading-order quantities. It is shown that they contribute to the
emergence of meson-exchange diagrams in the effective theory.
\par
iii) \textit{Generalization of the quark flavor content with the
inclusion of hidden flavors and doubly-open flavors}.
\par
Concerning the case of systems with hidden quark flavors,
the equations derived for systems with four different quark flavors
do not completely cover their description. The reason is that the
latter include additional interaction terms, represented by
quark-exchange diagrams in the direct channels, which are of order
$1/N_c^{}$. These diagrams are not generated by the conventional
one-gluon exchange diagrams and should be considered as parts of
the kernels of the Green's function integral equations and
incorporated in the corresponding scattering amplitudes. It is
shown that they ultimately produce specific finite contact terms
in the effective theory. 
\par
In spite of the existence of contact terms in the direct-channel
hidden-flavor case, their comparison with those of the recombination
channel indicates that they still remain at a secondary level and
do not seem to affect qualitatively the physical conclusions drawn
from the latter alone.
\par
In the case of doubly-open quark flavors, recombination and direct
channels become identical and the scattering process reduces to a
single channel. Here, however, the antisymmetrization condition
between identical quarks imposes additional constraints.
\par
The general conclusion of the previous study is that in 
two-dimensional QCD, the dynamics of the effective meson theory that
arises in the infrared limit is governed by the recombination
channels, involving quark exchanges.
\par
Quantitative predictions of the theory con\-cer\-ning tetraquarks
will be presented in a separate work.
\par
The plan of the paper is the following. After a brief summary of
two-particle dynamics, presented in Sec. \rf{s2}, we evaluate,
in Sec. \rf{s3}, in the infrared limit, the contributions of the
individual diagrams of the direct channels in the case of four
different flavors. Technical details are presented in Appendix
\rf{sa1}.
Sec. \rf{s4} is devoted to the emphasis on the role of crossed
diagrams in diquark systems in producing meson exchanges in the
effective theory.
In Sec. \rf{s5}, we evaluate the additional contributions present
in the hidden-flavor sector.
In Sec. \rf{s6}, the tetraquark bound-state equation,
obtained from the unitarized scattering amplitudes, is displayed
and the role of each of the contact terms coming from the
recombination and direct channels is emphasized. 
Section \rf{s7} is devoted to the particular case of doubly-open
quark flavors. Conclusion follows in Sec. \rf{s8}
\par

\section{Summary of two-particle dynamics} \lb{s2}

We consider two-dimensional QCD in the light-cone gauge in the
large-$N_c^{}$ limit \cite{'tHooft:1973jz,'tHooft:1974hx}.
We use notations and definitions introduced in
Ref. \cite{Sazdjian:2025mqg}.
The $\gamma$-matrix structure of the quark-gluon vertex and the
tensor decomposition of the color indices of the various terms
lead to simplified dynamical equations, where only one spinorial
component of the quark propagator enters. We shall represent in the
following the components of the quark and gluon propagators that
enter in the dynamical equations without their spinorial or Lorentz
tensor indices. We further use standard light-cone coordinates and
momenta.
\par
The gluon propgator is
\be \lb{2e1}
D(q)=\frac{i}{q_-^2+\lambda^2},
\ee
where $\lambda$ is a small mass term, introduced for the infrared
regulation. 
We shall, however, replace $\lambda$ in most of the calculations
by another quantity, $\Lambda$, which is more suitably incorporated
in the various formulas:
\be \lb{2e2}
\Lambda\equiv \frac{\sigma}{\lambda},
\ee
where $\sigma$ is the string tension, defined from the coupling
constant $g$ with the relation
\be \lb{2e3}
\sigma\equiv \frac{g^2N_c^{}}{4}(1-\frac{1}{N_c^2}).
\ee
The infrared regulator limit $\lambda\rightarrow 0$ is now
transcribed into the limit $\Lambda \rightarrow \infty$.
\par
The quark propagator with initial bare mass $m$, after inclusion of
the self-energy correction, becomes
\be \lb{2e4}
S(p)=\frac{ip_-^{}}{\Big[2p_+^{}p_-^{}-|p_-^{}|\Lambda
-m^{\prime 2}+i\epsilon\Big]},
\ee
where $m^{\prime 2}$ is defined as
\be \lb{2e5}
m^{\prime 2}\equiv m^2-\frac{2\sigma}{\pi}.
\ee
\par
The bound state equation for a system made of a quark $1$ and an
antiquark $\bar 2$ fields ultimately involves the reduced form
of the complete wave function $\phi$, defined as the
lightlike instantaneous limit of it:
\be \lb{2e6}
\varphi(r_-^{},p_-^{})=
\int \frac{dp_+^{}}{2\pi}\ \phi(r,p),
\ee
where $p$ is the quark momentum and $r$ the total momentum.
Furthermore, $\varphi$ must satisfy the spectral
conditions $0<p_-^{}<r_-^{}$, assuming $r_-$ is
positive. Actually, $\varphi$ depends only on the ratio
$x$ of $p_-^{}$ and $r_-$.
The bound state equation takes the form 
\begin{widetext}
\be \lb{2e7}
\Big[\ r^2-\frac{m_1^2}{x}-\frac{m_2^2}{(1-x)}\ \Big]\
\varphi(x)=-(\frac{2\sigma}{\pi}) \int_0^{1}dy
\frac{(\varphi(y)-\varphi(x))}{(y-x)^2},
\ \ \ \ \ \ x=\frac{p_-^{}}{r_-^{}},\ \ \ \ \ 0<x<1.
\ee
\end{widetext}
(The Principal Value prescription is understood in the integral.)
We notice that the equation is free of the infrared cutoff $\Lambda$,
which has been cancelled between the contributions of the quark
propagators and the singularity of the gluon propagator.
The spectrum of eigenvalues is discrete, characterized by an
integer quantum number $n$ $(=0,1,2,\ldots)$, and corresponds to
a confining potential. The eigenfunctions form a complete set and are
orthogonal among themselves for different quantum numbers.
They can be normalized according to the canonical orthonormality
condition $\int_0^1dx \varphi_m^*(x)\varphi_n(x)=\delta_{mn}^{}$.
\par
Introducing the two-quark free propagator,
\be \lb{2e8}
G_{12,0}^{}=S_1^{}S_2^{},
\ee
the complete wave function, for a quantum number $n$, takes the form,
\bea
\lb{2e9}
& &\phi_{n}^{}(r,x)
=\frac{2}{\sqrt{N_c^{}}}\,G_{12,0}^{}\,
\widetilde{\phi}_{n}^{}(r,x),\\
\lb{2e10}
& &\widetilde{\phi}_{n}^{}(r,x)
=-\frac{i}{r_-^{}}
(\frac{2\sigma}{\sqrt{\pi}})
\int_0^1dy\frac{\varphi_n^{}(y)}{(y-x)^2+\lambda^2/r_-^2}\nonumber \\
& &=\frac{i\sqrt{\pi}}{r_-^{}}
\Big[\ r_n^2-2\Lambda r_-\theta(x(1-x))\nonumber \\
& &\ \ \ \ \ \ \ \ \ \ \ \ \ \ -\frac{m_1^{\prime 2}}{x}
-\frac{m_2^{\prime 2}}{(1-x)}\ \Big]\varphi_{n}^{}(x).
\eea
($r_-^{}$ is assumed positive.)
One notices that the divergent part of
$\widetilde{\phi}_{n}^{}(r,x)$
in the limit $\Lambda\rightarrow \infty$ comes from
the contribution of the domain $0\leq x\leq 1$.   
\par
The quark-antiquark scattering amplitude $\mathcal{T}$
can be expressed as the sum of the contributions coming from
the one-gluon exchange diagram and the infinite sum of meson
intermediate states \cite{Callan:1975ps}:
\bea \lb{2e11}
& &\hspace{-0.5 cm}
\mathcal{T}(r;x,x')=-2\sigma \frac{i}{r_-^2(x-x')^2}
+i\sum_n^{}\frac{\widetilde{\phi}_n^{}(r,x)
\widetilde{\phi}_n^*(r,x')}{(r^2-r_n^2)}.\nonumber \\
& &
\eea
\par

\section{Contact terms in the direct channels with four different
quark flavors} \lb{s3}

Four-particle systems made of two quark and two antiquark fields
with four different quark flavors in the color-singlet representation
involve four different Green's functions, coupled together through
integral equations.  The two quarks are denoted with
labels $1$ and $3$, and the two antiquarks with labels $\bar 2$
and $\bar 4$, respectively.
Considering incoming and outgoing states with mesonic clusters,
one can distinguish four different channels in the transition process,
two of which are the ``direct'' ones, the ingoing and outgoing
clusters being the same, and the two others are the``recombination''
ones, the outgoing clusters having undergone a quark exchange.
The four different processes are:
\bea 
\lb{3e1}
& &\hspace{-0.5 cm}
(1\bar 2)+(3\bar 4) \longrightarrow (1\bar 2)+(3\bar 4),\ \ 
\mathrm{direct}\ 1\ \ (D1),\\
\lb{3e2}
& &\hspace{-0.5 cm}
(1\bar 2)+(3\bar 4) \longrightarrow (1\bar 4)+(3\bar 2),\ \ 
\mathrm{recomb.}\ 1\ \ (R1),\\
\lb{3e3}
& &\hspace{-0.5 cm}
(1\bar 4)+(3\bar 2) \longrightarrow (1\bar 4)+(3\bar 2),\ \ 
\mathrm{direct}\ 2\ \ (D2),\\
\lb{3e4}
& &\hspace{-0.5 cm}
(1\bar 4)+(3\bar 2) \longrightarrow (1\bar 2)+(3\bar 4),\ \ 
\mathrm{recomb.}\ 2\ \ (R2).
\eea
The equations of the Green's functions indicate that the above
four channels are actually decoupled into two independent sets,
the first one involving the first two channels and the second one
involving the third and fourth channels. The second set of equations
is obtained from the first set by the interchange of the
indices $\bar 2$ and $\bar 4$. This is why it is sufficient to
concentrate on the properties of the first set.
\par
The two-meson scattering amplitudes, defined from the four-particle
Green's functions and considered up to $1/N_c^2$-order terms,
involve Feynman diagrams made of quark and
gluon propagators and of meson wave functions \cite{Sazdjian:2025mqg}.
Because of the presence of the infrared regulator $\Lambda$ in
them, one faces products of diverging and vanishing factors that
should be evaluated in precision to check whether physical
quantities are finite and independent of $\Lambda$ and eventually,
in view of physical applications, to calculate them.
\par
Each quark propagator carries a damping factor $\Lambda^{-1}$,
while each gluon propagator produces through integration a diverging
factor $\Lambda$. Each meson wave function contains a diverging factor
$\Lambda$. However, this superficial counting of the powers of
$\Lambda$ is modified by integration: each integration of the $+$
component of the loop momenta removes one of the damping factors of
the quark propagators.
\par
Concerning the recombination-channel scattering amplitudes, three
diagrams contribute to order $1/N_c^{}$, the next terms being of order
$1/N_c^3$. Each of these diagrams is divergent, but their sum is
finite and calculable in terms of the reduced meson wave functions
$\varphi$. The result can be interpreted as an effective contact
term, designated by $K_R^{}$. (Unitarity requires
$K_{R1}^{}=K_{R2}^{}$.)
\par
The direct-channel scattering amplitudes contain several dozens of
diagrams to order $1/N_c^2$. To simplify the classification of
diagrams, we adopt the following notations by introducing quark
and antiquark indices in various two-particle quantities. A kernel
$k_{a\bar b}^{}$, corresponding to a gluon exchange between quark $a$
and antiquark $\bar b$, is defined as  
\be \lb{3e5}
k_{a\bar b}^{}\,\equiv 4\,G_{ab,0}^{}\,(-2\sigma D_{a\bar b}),
\ee
where $D_{a\bar b}$ is the gluon propagator $D$ [Eq. (\rf{2e1})]
exchanged between the quark $a$ and the antiquark $\bar b$.
(Similar definitions are also introduced for gluon exchanges
between two quarks.) $G_{ab,0}^{}$ has a similar definition as in
(\rf{2e8}), $G_{ab,0}^{}=S_a^{}S_b^{}$.
The corresponding scattering amplitude [Eq. (\rf{2e11})] can be
rewritten in the form
\be \lb{3e6}
G_{ab,0}^{}4\mathcal{T}_{a\bar b}^{}\equiv k_{a\bar b}^{}+
G_{ab,0}^{}4\widetilde{\mathcal{T}}_{a\bar b}^{},
\ee
where $\widetilde{\mathcal{T}}_{a\bar b}^{}$ contains only the
contributions of the meson poles. (The factors 4, introduced in
Eqs. (\rf{3e5}) and (\rf{3e6}), are reminiscent of the contribution
of the dominant Dirac $\gamma$ matrices present at the vertices
and in the quark propagators.) 
\par
Introducing the four-particle free Green's function,
\be \lb{3e7}
G_0^{}=S_1^{}S_2^{}S_3^{}S_4^{},
\ee
the $D1$-direct-channel scattering amplitude $\mathcal{T}_{D1}^{}$
can then be expressed in the following form:
\be \lb{3e8}
N_c^2G_0^{}\mathcal{T}_{D1}^{}G_0^{}=\
\Big\{(a)+(b)+(c)+(d)+(e)\Big\},
\ee
where the symbols in the right-hand side have the expressions
\newpage
\bea
\lb{3e9}
(a)&=&(1+k_{13}^{}+k_{\bar 2\bar 4}^{})\,
k_{1\bar 4}^{}k_{3\bar 2}^{}\,
(1+k_{13}^{}+k_{\bar 2\bar 4}^{})\,G_0^{},\\
\lb{3e10}
(b)&=&(1+k_{13}^{}+k_{\bar 2\bar 4}^{})\,(k_{1\bar 4}^{}
G_{3\bar 2,0}^{}
4\widetilde{\mathcal{T}}_{3\bar 2}^{}+k_{3\bar 2}^{}G_{1\bar 4,0}^{}
4\widetilde{\mathcal{T}}_{1\bar 4}^{})\nonumber \\
& &\ \ \ \ \ \ \ \ \ 
\times (1+k_{13}^{}+k_{\bar 2\bar 4}^{})\,G_0^{},\\
\lb{3e11}
(c)&=&(1+k_{13}^{}+k_{\bar 2\bar 4}^{})\,G_{3\bar 2,0}^{}
4\widetilde{\mathcal{T}}_{3\bar 2}^{}\,G_{1\bar 4,0}^{}
4\widetilde{\mathcal{T}}_{1\bar 4}^{}\nonumber \\
& &\ \ \ \ \ \ \ \ \ 
\times (1+k_{13}^{}+k_{\bar 2\bar 4}^{})\,G_0^{},\\
\lb{3e12}
(d)&=&(1+k_{13}^{}+k_{\bar 2\bar 4}^{})\,(G_{3\bar 2,0}^{}
4\widetilde{\mathcal{T}}_{3\bar 2}^{}+G_{1\bar 4,0}^{}
4\widetilde{\mathcal{T}}_{1\bar 4}^{})\nonumber \\
& &\ \ \ \ \ \ \ \ \ 
\times (1+k_{13}^{}+k_{\bar 2\bar 4}^{})\,G_0^{},\\
\lb{3e13}
(e)&=&(1+k_{13}^{}+k_{\bar 2\bar 4}^{})\,
(k_{3\bar 2}^{}+k_{1\bar 4}^{})\,
(1+k_{13}^{}+k_{\bar 2\bar 4}^{})\,G_0^{}\nonumber \\
& &\ \ \ \ \ +\Big[\,(k_{13}^2+k_{\bar 2\bar 4}^2
+k_{13}^{}k_{\bar 2\bar 4}^{})-(k_{1\bar 4}^{}+k_{3\bar 2}^{})\,\Big]
\,G_0^{}.\nonumber \\
& &
\eea
The on-mass shell scattering amplitude is obtained by projection
of expression (\rf{3e8}) on the external meson states. We consider
in the present work the case of elastic scattering, meaning that
the global set of four meson states of the outgoing channels is
the same as that of the ingoing channels.
\par
Among the five categories of diagram introduced above, category (c)
plays a distinguished role. In the limit $\Lambda\rightarrow\infty$,
it reduces to the finite unitarity diagram generated by the
recombination-channel contact term $K_R^{}$ with two-meson
intermediate states.
\par
The diagrams of the remaining categories ((a), (b), (d), (e)) have
the particular property that when the leading singularities of the
gluon propagators are considered for the evaluation of the leading
effects in $\Lambda$, one of the gluon propagators factorizes out
of the integrals, carrying out the momentum transfer of the external
mesons, $(r_{1\bar 2-}'-r_{1\bar 2-}^{})$.
Therefore, the gluon propagators provide singularities with one
degree less in $\Lambda$ than superficially expected. The whole
contribution of each diagram becomes in that case finite. However,
the presence of an explicit gluon propagator would mean at the level
of each diagram that the interaction between the mesons is confining.
It is therefore necessary, as for the infrared diverging quantities,
to verify that the sum of such quantities does indeed vanish.
(A few diagrams not containing gluon propagators lead to the
appearance of delta functions, which, however, can be converted in
the infrared limit, by an equivalence relation, into a gluon
propagator (cf. Appendix \rf{sa1})). It has been verified in
\cite{Sazdjian:2025mqg} that in each category mentioned above, taking
the sum of the corresponding diagrams the singularity carried by the
gluon propagator vanishes, leaving a nonsingular finite quantity in
the momentum transfer variable, which might lead to the existence of
a contact term in the direct channels. However, due to the large number
of diagrams and the complicated structure of momentum dependences, the
values of those contact terms were left undetermined. It is one of the
aims of the present work to provide the complete evaluation of the
corresponding quantities.
\par
Two illustrative figures of the above diagrams are presented in
Figs. \rf{f1} and \rf{f2}. 
In these figures, the external circles represent the external meson
wave functions, such as $\widetilde{\phi}_{1\bar{2}}^{}$ and
$\widetilde{\phi}_{3\bar{4}}^{}$ for the incoming ones, and
$\widetilde{\phi}_{1\bar{2}}^*$ and $\widetilde{\phi}_{3\bar{4}}^*$
for the outgoing ones. Solid lines represent quark and
antiquark propagators, whose flavor quantum number is also indicated,
and the curly lines gluon propagators.
Thick double lines in Fig. \rf{f2} represent a meson propagator
contained in the scattering amplitude
$\widetilde{\mathcal{T}}_{1\bar 4}^{}$,
whose flavor and excitation quantum numbers are also indicated,
encircled by the accompanying meson wave functions.
\bfg 
\bc
\includegraphics[scale=0.6]{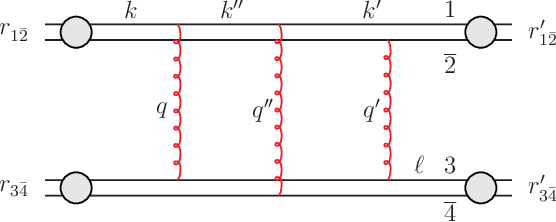}
\caption{A typical diagram contributing to Eq. (\rf{3e9}), with 
three-gluon exchanges, corresponding to $k_{13}^{}$, $k_{1\bar 4}^{}$
and $k_{3\bar 2}^{}$. The momentum routings of the quarks and the
antiquarks are from right to left.}  
\lb{f1} 
\ec
\efg
\par
\bfg 
\bc
\includegraphics[scale=0.6]{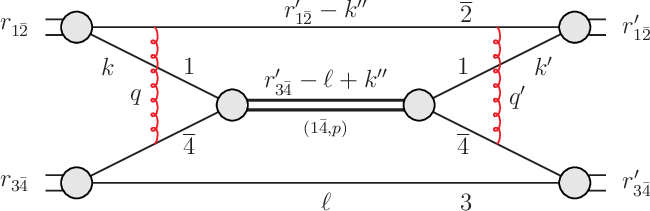}
\caption{A typical diagram contributing to Eq. (\rf{3e12}), with 
two-gluon exchanges, each corresponding to $k_{\bar 2\bar 4}^{}$.
Thick double lines represent a meson propagator, whose flavor and
excitation quantum numbers are also indicated. The momentum routings
of the quarks and the antiquarks are from right to left.}   
\lb{f2} 
\ec
\efg
\par
Technical details of the evaluation of the diagrams of Eqs.
(\rf{3e9}), (\rf{3e10}), (\rf{3e12}) and (\rf{3e13}) are presented
in Appendix \rf{sa1}.
Designating by $I_a^{(s)}$ the contribution of a diagram,
labeled by its category, $(s)$, where $(s)$ designates one of the
categories (a), (b), (d) and (e) of Eqs. (\rf{3e9})-(\rf{3e13}),
and by a distinctive index $a$, specific to the diagram, its final
expression can be brought, up to a kinematic multiplicative constant,
common to all diagrams, that will be omitted, into the following form:
\be \lb{3e14}
I_a^{(s)}=
\frac{2\sigma}{(r_{1\bar 2-}'-r_{1\bar 2-}^{})^2}
\int\frac{dk_-^{}}{2\pi}\frac{d\ell_-^{}}{2\pi}\,
\widetilde{I}_a^{(s)},
\ee
\begin{widetext}
\be \lb{3e15}
\widetilde{I}_a^{(s)}=c_a^{(s)}\sum_{i,j=1}^2b_{a,ij}^{(s)}\,
\varphi_{1\bar 2}^{}(r_{1\bar 2-}^{},f_i^{}(k_-^{}))\,
\varphi_{1\bar 2}^{}(r_{1\bar 2-}',k_-^{})\, 
\varphi_{3\bar 4}^{}(r_{3\bar 4-}^{},g_j^{}(\ell_-^{}))\,
\varphi_{3\bar 4}^{}(r_{3\bar 4-}',\ell_-^{}),
\ee
\end{widetext}
where $c_a^{(s)}$ is a coefficient, specific to the diagram and
resulting from the details of the calculation, and $f_i^{}$ and $
g_j^{}$ are functions of the corresponding arguments, also
accompanied by a specific coefficient $b_{a,ij}^{(s)}$.
The latter are normalized as
\be \lb{3e16}
\sum_{i,j=1}^2b_{a,ij}^{(s)}=1.
\ee
The expressions of $f_i^{}$ and $g_j^{}$ are the following:
\bea \lb{3e17} 
f_1^{}=k_-^{},\ \ \ \ 
f_2^{}&=&k_-^{}+r_{1\bar 2-}^{}-r_{1\bar 2-}',\nonumber \\
g_1^{}=\ell_-^{},\ \ \ \
g_2^{}&=&\ell_-^{}+r_{1\bar 2-}'-r_{1\bar 2-}^{}\nonumber \\
&=&\ell_-^{}+r_{3\bar 4-}^{}-r_{3\bar 4-}'.
\eea
The four terms that may be present in the sum involving $i$ and
$j$ in Eq. (\rf{3e15}) can be designated by four different group
labels:
\bea \lb{3e18}
& &\mathrm{group\ 1}:\ [f_1^{},g_1^{}],\ \ \ \ \ \ 
\mathrm{group\ 2}:\ [f_2^{},g_1^{}],\nonumber \\
& &\mathrm{group\ 3}:\ [f_2^{},g_2^{}],\ \ \ \ \ \ 
\mathrm{group\ 4}:\ [f_1^{},g_2^{}].\nonumber \\
& &
\eea
\par
Using the group labeling (\rf{3e18}), the sum concerning the
elements $b$ of Eq. (\rf{3e15}) can be represented in a more
condensed form:
\be \lb{3e19}
b_{a,11}^{(s)}[1]+b_{a,21}^{(s)}[2]+b_{a,22}^{(s)}[3]
+b_{a,12}^{(s)}[4],
\ee
where the wave functions with their argument dependences are
represented by the group numbers indicated inside the brackets.
\par
We present in Tables \rf{t1}-\rf{t4}, at the end of Appendix \rf{sa1},
the values of the coefficient $c$ of each diagram, classified
according to its category, (a), (b), (d), (e)
[Eqs. (\rf{3e9})-(\rf{3e13})], together with the corresponding
group labels with their multiplicative coefficient $b$.
The following observations can be drawn.
\par
Taking inside the wave functions of Eq. (\rf{3e15}) the limit
of zero momentum transfer amounts to ignoring the differences
between the group elements and therefore to equating, according
to Eq. (\rf{3e16}), each sum over $b$ to 1. One then verifies
that the sum of the coefficients $c$ in each category of diagram
is equal to zero:
\be \lb{3e20}
\sum_ac_a^{(s)}=0,\ \ \ \ \ (s)=(a),\,(b),\,(d),\,(e).
\ee
This means that in each category of diagram the sum of the leading
singularities coming from the gluon propagators vanishes, a result
already mentioned in Ref. \cite{Sazdjian:2025mqg}.
\par
Considering now the detailed contributions of the wave functions,
reflected by the values of the coefficients $b$, one finds that,
after summing in each category the contributions of the groups
with the accompanying coefficients $b$ and $c$, it is the same
group structure that appears in all the categories, which is the
following:
\be \lb{3e21}
\widetilde{I}^{(s)}=\sum_a\widetilde{I}_a^{(s)}=\tilde{c}^{(s)}\,
\Big(\,[1]+[3]-[2]-[4]\,\Big),
\ee
with the values of the coefficients $\tilde{c}$,
\bea \lb{3e22}
& &\tilde{c}^{(a)}=-\frac{1}{12},\ \ \ 
\tilde{c}^{(e)}=\frac{7}{12},\ \ \ 
\tilde{c}^{(d)}=-1,\ \ \  \tilde{c}^{(b)}=-\frac{8}{12}.\nonumber \\
& &
\eea
\par
Summing all contributions, one obtains
\be \lb{3e23}
\widetilde{I}=\sum_{(s)} \widetilde{I}^{(s)}=-\frac{7}{6}
\Big(\,[1]+[3]-[2]-[4]\,\Big).
\ee
Explicitly, coming back to the complete expressions (\rf{3e14}),
one has
\begin{widetext}
\bea \lb{3e24}
I&=&\sum_{(s),a}I_a^{(s)}=
-\frac{7}{6}\frac{2\sigma}{(r_{1\bar 2-}'-r_{1\bar 2-}^{})^2}\,
\int\frac{dk_-^{}}{2\pi}\frac{d\ell_-^{}}{2\pi}\,\Big\{
\varphi_{1\bar 2}^{}(r_{1\bar 2-}^{},k_-^{})\,
\varphi_{3\bar 4}^{}(r_{3\bar 4-}^{},\ell_-^{})\nonumber \\
& &\ \ \ \ +
\varphi_{1\bar 2}^{}(r_{1\bar 2-}^{},
k_-^{}+r_{1\bar 2-}^{}-r_{1\bar 2-}')\,
\varphi_{3\bar 4}^{}(r_{3\bar 4-}^{},
\ell_-^{}+r_{1\bar 2-}'-r_{1\bar 2-}^{})\nonumber \\
& &\ \ \ \ -\varphi_{1\bar 2}^{}(r_{1\bar 2-}^{},
k_-^{}+r_{1\bar 2-}^{}-r_{1\bar 2-}')\,
\varphi_{3\bar 4}(r_{3\bar 4-}^{},\ell_-^{})\nonumber \\
& &\ \ \ \ -
\varphi_{1\bar 2}^{}(r_{1\bar 2-}^{},k_-^{})\,
\varphi_{3\bar 4}^{}(r_{3\bar 4-}^{},
\ell_-^{}+r_{1\bar 2-}'-r_{1\bar 2-}^{})\ \Big\}\
\varphi_{1\bar 2}^{}(r_{1\bar 2-}',k_-^{})\,
\varphi_{3\bar 4}^{}(r_{3\bar 4-}',\ell_-^{}).
\eea
It is now possible to make inside the curly brackets an expansion
of the wave functions in terms of the momentum transfer component
$(r_{1\bar 2-}'-r_{1\bar 2-}^{})$ up to second order. One obtains
\be \lb{3e25}
I=\frac{7}{6}2\sigma
\int\frac{dk_-^{}}{2\pi}\frac{d\ell_-^{}}{2\pi}\,
\Big(\frac{\partial}{\partial k_-^{}}
\varphi_{1\bar 2}^{}(r_{1\bar 2-}^{},k_-^{})\Big)\,
\varphi_{1\bar 2}^{}(r_{1\bar 2-}',k_-^{})
\Big(\frac{\partial}{\partial \ell_-^{}}
\varphi_{3\bar 4}^{}(r_{3\bar 4-}^{},\ell_-^{})\Big)\,
\varphi_{3\bar 4}^{}(r_{3\bar 4-}',\ell_-^{}).
\ee
One notices the cancellation of the gluon propagator singularity.
Expression (\rf{3e25}) is now finite at zero momentum transfer,
for which the contact terms are calculated. One can then take the
limit $r_{1\bar 2-}'\rightarrow r_{1\bar 2-}^{}$ inside the
$r_{1\bar 2-}'$- and $r_{3\bar 4-}'$-dependent wave functions.
One obtains
\be \lb{3e26}
I=\frac{7}{24}2\sigma
\int_0^{r_{1\bar 2-}^{}}\frac{dk_-^{}}{2\pi}
\frac{\partial}{\partial k_-^{}}
\varphi_{1\bar 2}^{2}(r_{1\bar 2-}^{},k_-^{})\,
\int_0^{r_{3\bar 4-}^{}}\frac{d\ell_-^{}}{2\pi}\,
\frac{\partial}{\partial \ell_-^{}}
\varphi_{3\bar 4}^{2}(r_{3\bar 4-}^{},\ell_-^{})=0.
\ee
(The derivatives give zero by integration because of the vanishing
of the wave functions at the boundaries.)
\par
One therefore finds that the possibly existing contact term
$K_{D1}^{}$ is null. A similar result is also obtained for
$K_{D2}^{}$.
\par
\end{widetext}

\section{Role of crossed diagrams in diquark systems} \lb{s4}

To complete the determination of the contact terms in meson-meson
scattering amplitudes in the case of four different flavors, we
focus in this section on the role of crossed diagrams in gluon
exchanges in the recombination-channel processes, which has not
been considered in Ref. \cite{Sazdjian:2025mqg}.
\par
In quark-antiquark scattering amplitudes, crossed diagrams contribute
to subleading terms in $1/N_c^{}$; they are classified as nonplanar
diagrams, as compared with the ladder diagrams, which are classified
as planar in color space. This is not the case in quark-quark
scattering amplitudes, where the roles are reversed. Crossed diagrams
become planar and the ladder diagrams become nonplanar. We illustrate
in Fig. \rf{f3} the comparison of the two-gluon crossed diagram in
diquark system with the two-gluon ladder diagram in quark-antiquark
system, without contraction of the external particle color indices.
Both of them behave as $O(N_c^{-1})$. Furthermore, there is a definite
correspondence between them through the exchange of the ingoing
momentum $p_2'$ with minus the outgoing momentum, $-p_2^{}$,
characterized as $s-u$ exchange.
\par
\bfg 
\bc
\includegraphics[scale=0.6]{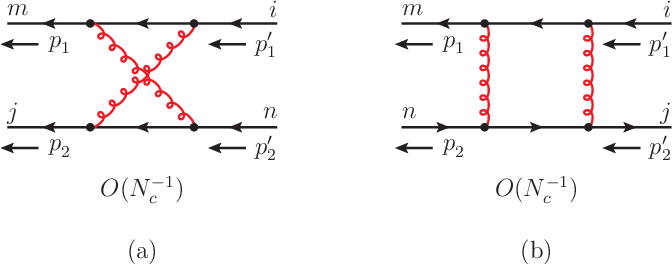}
\caption{(a) Crossed diagram in diquark system; (b) box diagram in
quark-antiquark system. The correspondence is obtained with the
exchanges $p_2'\leftrightarrow -p_2^{}$. The $N_c^{}$-power counting
is done without contraction of external color indices. The latin
letters $\{i,\,j,\,m,\,n\}$ are color indices of the quarks and
antiquarks.}
\lb{f3} 
\ec
\efg
\par
A similar correspondence also exists for the subleading diagrams in
both systems, illustrated in Fig. \rf{f4}. The two-gluon ladder
diagram in diquark system and the crossed diagram of quark-antiquark
system behave as $O(N_c^{-2})$, with the same correspondence as in
the previous case.
\bfg 
\bc
\includegraphics[scale=0.6]{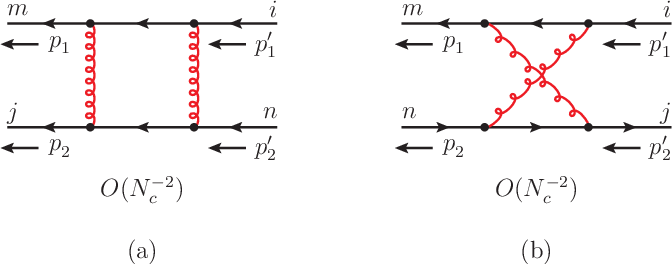}
\caption{(a) Box diagram in diquark system; (b) crossed diagram in
quark-antiquark system. Same remarks as in Fig. \rf{f3}.}
\lb{f4} 
\ec
\efg
\par
The correspondence extends to higher-order diagrams, with $n$-gluon
exchanges, considering now maximally-crossed diagrams (each gluon
line cutting all other gluon lines) and the ladder diagrams. This
is illustrated in the case of three-gluon exchanges in Fig. \rf{f5}. 
\par
\begin{figure}
\bc
\includegraphics[scale=0.55]{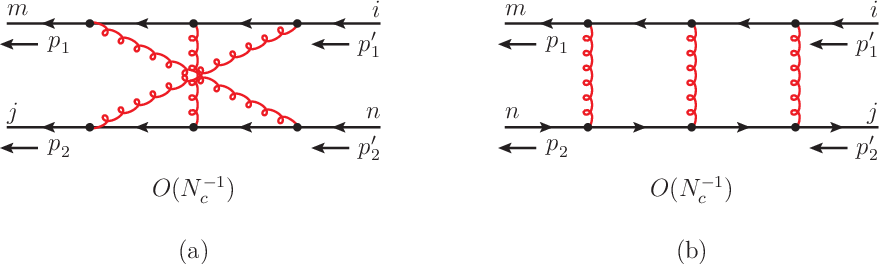}
\caption{(a) $N_c^{}$-leading maximally-crossed diagram with
three-gluon exchanges in diquark system; (b) the corresponding
ladder diagram in quark-antiquark system. Same remarks as in Fig.
\rf{f3}.}
\lb{f5} 
\ec
\end{figure}
\par
The one-gluon exchange diagram, which also behaves as
$O(N_c^{-1})$, is invariant under the exchange
$p_2'\leftrightarrow -p_2^{}$, which means that it can be included
in the previous sums of both systems.
\par
We thus obtain in the quark-antiquark system the sum of all ladder
diagrams, representing the $N_c^{}$-leading contribution of the
quark-antiquark scattering amplitude. In the diquark system, we
obtain the sum of all $N_c^{}$-leading diagrams of the kernel of
the integral equation of the scattering amplitude.
\par
The correspondence between the color structures of both systems is
realized in the following way. In the quark-antiquark system, the
one-gluon exchange diagram has a color structure proportional to
the tensor $(\delta_{\ \ n}^{m}
\delta_{\ i}^{j}-\frac{1}{N_c^{}}\delta_{\ \ i}^{m}\delta_{\ n}^{j})$.
(Cf. Fig. \rf{f3} for the definition of color indices of ingoing and
outgoing particles.) The latter can be decomposed into a sum of
singlet and adjoint representations, represented by
$\Big(\delta_{\ n}^m\delta_{\ i}^j\,(1-\frac{1}{N_c^2})
-\frac{1}{N_c^{}}(\delta_{\ i}^m\delta_{\ n}^j
-\frac{1}{N_c}\delta_{\ n}^m\delta_{\ i}^j)\Big)$. The ladder
iteration of this diagram in the quark-antiquark system duplicates
each of the above irreducible representations separately, so that
the resulting scattering amplitude is itself represented as a sum of
the two representations. On practical grounds, the adjoint
representation contributes only to subleading sectors in $1/N_c^{}$
and could be neglected \cite{Sazdjian:2025mqg}. The singlet
representation, $\delta_{\ n}^m\delta_{\ i}^j$, is not, however,
a singlet in the diquark system, where the ingoing and outgoing
color indices have been changed. Rather, it is decomposed as a
sum of the symmetric and antisymmetric representations of the new
system, $\delta_{\ \ n}^{m}\delta_{\ i}^{j}=\frac{1}{2}\Big(
(\delta_{\ \ n}^{m}\delta_{\ i}^{j}+\delta_{\ \ i}^{m}\delta_{\ n}^{j})
+(\delta_{\ \ n}^{m}\delta_{\ i}^{j}-\delta_{\ \ i}^{m}\delta_{\ n}^{j}) 
\Big)$. (Had we kept the adjoint representation, the coefficients of
the two representations would be different; this would not have,
however, any qualitative impact on the results mentioned below.)
This tensor, in turn, is
contracted with that of the antidiquark system $(\bar 2\bar 4)$ to
yield a globally four-particle color-singlet system. The diquark system
recovers the series of meson bound-state poles of the quark-antiquark
system [Eq. (\rf{2e11})], after making in it the interchange of
momenta described previously.
\par
If we designate by
$\mathcal{T}_{\{q\bar q\}}^{mn,ji}(p_1^{},p_2^{};p_1',p_2')$
and $K_{\{qq\}}^{mj,ni}(p_1^{},p_2^{};p_1',p_2')$
the quark-anti\-quark scattering amplitude and the kernel of the
quark-quark scattering amplitude, respectively, we obtain the following
equality:
\be \lb{4e1}
K_{\{qq\}}^{mj,ni}(p_1^{},p_2^{};p_1',p_2')=
\mathcal{T}_{\{q\bar q\}}^{mn,ji}(p_1^{},-p_2';p_1',-p_2^{}).
\ee
\par
We have represented in Fig. \rf{f6} the two-gluon exchange crossed
diagram of the diquark system $(13)$, contributing to the meson
recombination scattering amplitude, and, after summation of all
maximally-crossed diagrams, one of the final $(1\bar 3)$
meson-exchange diagrams.
\par
\begin{figure}
\bc
\includegraphics[scale=0.55]{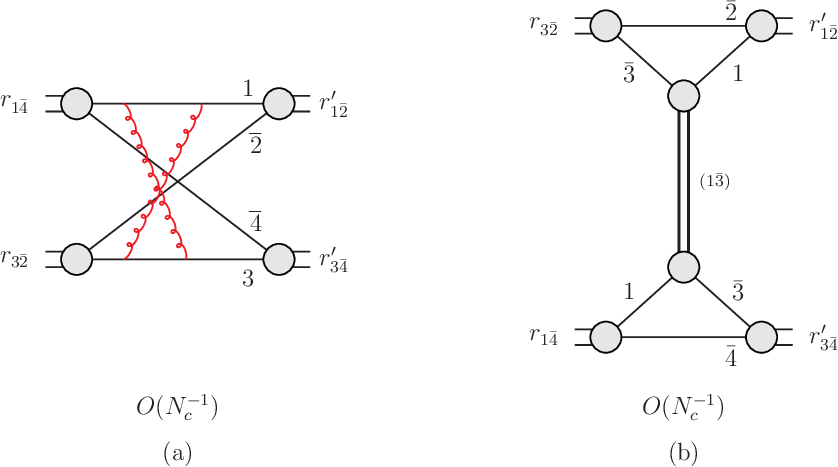}
\caption{(a) First crossed diagram of the (13) diquark system
contributing, together with the series of other maximally
crossed diagrams, to the formation of the $(1\bar 3)$ meson
exchanges in the recombination process, right figure (b).}
\lb{f6} 
\ec
\end{figure}
\par
The considerations presented above can also be applied to the
antidiquark system $(\bar 2\bar 4)$ of the recombination channel.
One ends up with meson-exchange diagrams, where the exchanged meson
is of type $(4\bar 2)$.
\par
The meson-exchange diagrams found above involve at their vertices
triangular diagrams, representing generalized three-meson couplings
(Fig. \rf{f6}). The calculation of this type of diagrams will be
presented in Sec. \rf{s5}, where they appear in the case of
hidden flavors. We simply mention here their main property of being
finite and calculable from the knowledge of the meson wave functions.
In particular, in approximations where they are assimilated to
constants, the whole diagram contribution reduces to a
constant, representing an effective contact term that should be
included in the evaluation of the recombination-channel contact
term. Designating the contact term found in Ref.
\cite{Sazdjian:2025mqg} by $\widetilde{K}_R^{}$ and those found above
by $K_{R,1\bar 3}^{}$ and $K_{R,4\bar 2}^{}$, one obtains for the
total contact term in the recombination channel
\be \lb{4e2}
K_R^{}=\widetilde{K}_R^{}+K_{R,1\bar 3}^{}+K_{R,4\bar 2}^{}.
\ee
(The expressions of $K_{R,1\bar 3}^{}$ and $K_{R,4\bar 2}^{}$
are given in Eqs. (\rf{5e11}) and (\rf{5e12}).)
\par
Crossed diagrams of diquark subsystems also appear in the direct
channels of the meson-meson scattering amplitudes. However, the
global topology of the corresponding diagrams is such that the
two intermediate-meson wave functions that appear in the
meson-exchange process do not satisfy the spectral conditions of
the $\Lambda$-leading component of the wave functions
$\widetilde{\phi}$ [Eq. (\rf{2e10})]. This leads, in the
infinite-$\Lambda$ limit, to the vanishing of the whole contribution
of the diagram. Therefore, this category of diagrams can be ignored
in direct channels.
\par

\section{Contact terms in the direct channels with hidden flavors}
\lb{s5}

\begin{figure*}
\bc
\hspace{-2.5 cm}
\includegraphics[scale=0.65]{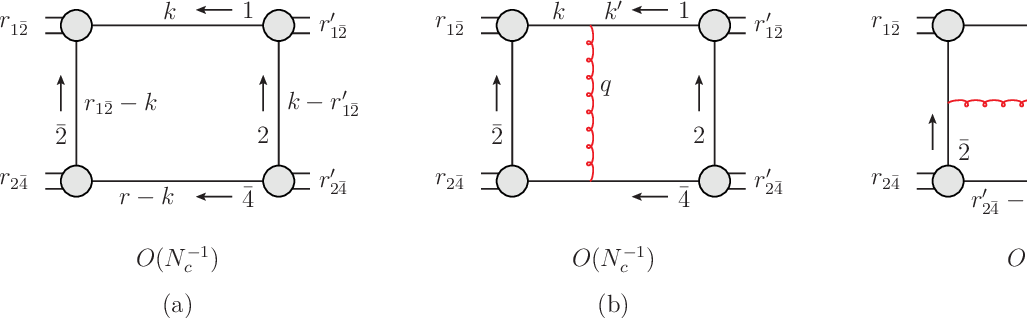}
\caption{Additional diagrams inherent to the hidden-flavor case.
The momentum routings of the external mesons are from right to left.}  
\lb{f7} 
\ec
\end{figure*}
\par
\begin{figure*}
\bc
\includegraphics[scale=0.65]{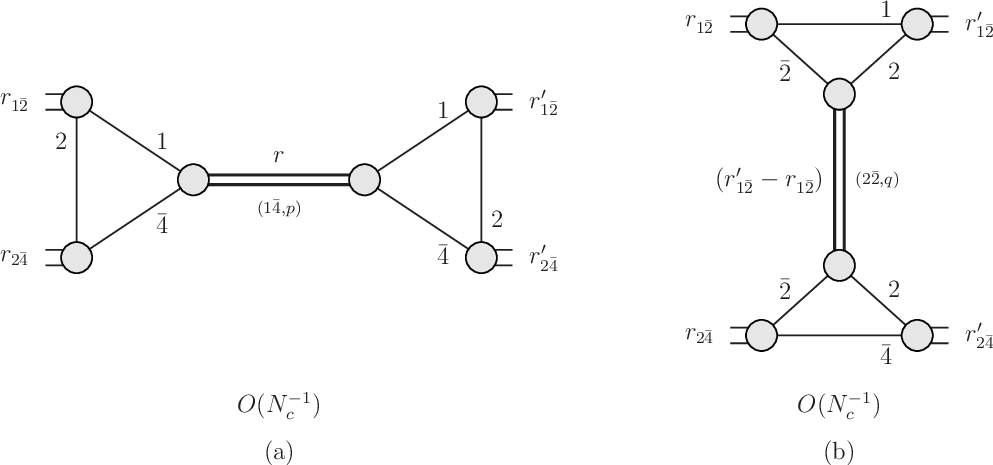}
\caption{Additional diagrams inherent to the hidden-flavor case.
The momentum routings of the external mesons are from right to left.}  
\lb{f8} 
\ec
\end{figure*}
\par
We consider in this section the case of hidden flavors, where a
given flavor is present simultaneously with a quark and with an
antiquark.
In reference to the system of four distinct flavors, designated by
$(1\bar 23\bar 4)$, we replace the flavor 3 by 2, having now the
system $(1\bar 22\bar 4)$. It is clear that all contributions found
in the former case, remain also valid in the present case; one simply
has to make there the above substitution of indices. However, in
addition to those diagrams, one finds now new categories of diagrams
resulting essentially from the annihilation process of the quark 2 and
the antiquark $\bar 2$.
We present in Figs. \rf{f7} and \rf{f8} the corresponding
$N_c^{}$-leading diagrams, occurring in the direct channel $D1$
[Eq. (\rf{3e1})], which behave as $O(N_c^{-1})$, in
distinction from the previously considered diagrams of four different
flavors, which behave as $O(N_c^{-2})$. 
\par
These diagrams cannot be generated by gluon exchanges and therefore
they should be considered as parts of the kernels of the integral
equations of the Green's functions and incorporated as such in
the scattering amplitudes that are calculated at the present stage
up to terms of order $N_c^{-2}$; at the final stage, they will be
iterated through the unitarization procedure. Notice that diagram
\rf{f8}(a) is typical of the mixing phenomenon in the $s$-channel
of the four-quark system with ordinary mesons. 
\par
The calculation of the diagrams of Fig. \rf{f7} is done using the
method explained in \cite{Sazdjian:2025mqg} (cf. in particular
the calculation of the recombination-channel diagrams) and also
summarized in Appendix \rf{sa1}. One first integrates with respect
to the $+$ component of the loop momenta; this operation lowers by
one degree the total damping $\Lambda$-power of the quark
propagators concerned by the corresponding momentum. Each gluon
line introduces, in general, one diverging $\Lambda$ factor. Finally,
each meson wave function introduces a diverging $\Lambda$ factor
[Eq. (\rf{2e10})], provided it satisfies the relevant spectral
conditions.
\par
It turns out that along the vertical quark lines of Figs. \rf{f7}(a)
and \rf{f7}(b) the spectral conditions are not satisfied for one of
the wave functions (assuming the external meson momenta have positive
$-$ components); this is also reflected on another wave function of
the horizontal line. Therefore, the external meson wave functions can
globally introduce only a power 2 of $\Lambda$. This is not sufficient
to prevent the diagrams from vanishing.
\par
The behavior of diagram (c) of Fig. \rf{f7} is different. Here, the
gluon line, at the cost of being nonsingular, can transmit to the
vertical quark lines enough momenta to maintain the validity of the
spectral conditions of the wave functions. The diagram remains finite
with a gluon propagator that is no longer singular. The calculation
can be simplified in the approximation of zero momentum transfer and
with the choice $r_{1\bar 2-}'=r_{2\bar 4-}'$ (the amplitude being
independent of the $+$ component of the external momenta). One finds
a constant contact term:
\be \lb{5e1}
\widetilde{K}_{D1}^{}=(\frac{2\sigma}{\pi})\frac{\pi}{N_c}
\int_0^1dx\int_0^1dy\,\frac{\varphi_{1\bar 2}^2(x)\,
\varphi_{2\bar 4}^2(y)}{(1-x+y)^2}.
\ee
Notice that the gluon propagator contribution, represented by the
last term, is generally not singular, except at the simultaneous
particular values $x=1$ and $y=0$; it, however, yields a finite
integral due to the vanishing of the wave functions at the boundaries.
\par
The calculation of the diagrams of Fig. \rf{f8} hinges on that of the
elementary triangular diagrams, one of which being represented in more
detail in Fig. \rf{f9}.
\par
\bfg 
\bc
\includegraphics[scale=0.75]{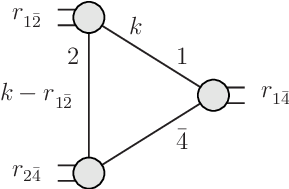}
\caption{Triangular diagram. The momentum routings of the external
mesons are from right to left.}  
\lb{f9} 
\ec
\efg
\par
The calculation of the triangular diagram of Fig. \rf{f9} uses the
same method as for diagram \rf{f7}(c) above (also calculated in
\cite{Callan:1975ps}). It turns out that along the vertical quark
line one of the meson wave functions cannot satisfy the spectral
conditions and contributes with a factor $\Lambda^0$. This ensures
the finiteness of the diagram in the infinite-$\Lambda$ limit.
According to which of the wave functions
$\widetilde{\phi}_{1\bar 2}^{}$ or $\widetilde{\phi}_{2\bar 4}^{}$
respects the spectral conditions, one has different integration
bounds of the internal momentum component $k_-^{}$. Concerning 
the wave function violating the spectral conditions, one has to use
the integral expression given in the first line of Eq. (\rf{2e10}),
in which $\lambda$ can be taken zero from the start.
One finds for the triangular diagram of Fig. \rf{f9} the expression
\begin{widetext}
\bea \lb{5e2}
A_{tr,p}^{}&=&i4\pi\sqrt{\frac{\pi}{N_c^{}}}(\frac{2\sigma}{\pi})
\Big\{\int_0^{r_{2\bar{4}-}^{}}\frac{dk_-^{}}{2\pi}
\varphi_{1\bar 4,p}^{}\Big(\frac{r_{1\bar{4}-}^{}-k_-^{}}
{r_{1\bar{4}-}^{}}\Big)
\varphi_{2\bar 4}^{}\Big(\frac{r_{2\bar{4}-}^{}-k_-^{}}
{r_{2\bar{4}-}^{}}\Big)
\int_0^{r_{1\bar{2}-}^{}}\frac{dl_-^{}}{2\pi}
\frac{\varphi_{1\bar 2}^{}\Big(\frac{l_-}{r_{1\bar{2}-}^{}}\Big)}
{(l_--(r_{1\bar{4}-}^{}-k_-))^2}\nonumber \\
& &\ \ \ \ \ \ -\int_0^{r_{1\bar{2}-}^{}}\frac{dk_-^{}}{2\pi}
\varphi_{1\bar 4,p}^{}\Big(\frac{k_-^{}}{r_{1\bar{4}-}^{}}\Big)
\varphi_{1\bar 2}^{}\Big(\frac{k_-^{}}{r_{1\bar{2}-}^{}}\Big)
\int_0^{r_{2\bar{4}-}^{}}\frac{dl_-^{}}{2\pi}
\frac{\varphi_{2\bar 4}^{}\Big(\frac{l_-}{r_{2\bar{4}-}^{}}\Big)}
{(l_--(k_--r_{1\bar{2}-}^{}))^2}\Big\},
\eea
\end{widetext}
where we have indicated with the label $p$ the excitation quantum
number of the intermediate state meson $(1\bar 4)$, while the two
other mesons are considered in their ground states.
\par
Defining the quantities $A_p^{}$ and $\alpha$ as
\be \lb{5e3}
A_{tr,p}^{}=\frac{i}{\pi}\sqrt{\frac{\pi}{N_c^{}}}(\frac{2\sigma}{\pi})
A_{p}^{},\ \ \ \ \ \ \ \ \
\alpha=\frac{r_{1\bar{2}-}^{}}{r_{2\bar{4}-}^{}},
\ee
and introducing the usual variables $x$ or $y$ of the wave functions
$\varphi$ [Eq. (\rf{2e7})], Eq. (\rf{5e2}) takes the form
\begin{widetext}
\bea \lb{5e4}
A_{p}^{}(\alpha)&\equiv&
\frac{1}{\alpha}A_{p,1}^{}(\alpha)-\alpha A_{p,2}^{}(\alpha)
\nonumber \\
&=&\frac{1}{\alpha}
\int_0^1dx\,\varphi_{1\bar 4,p}^{}(1-x\frac{1}{1+\alpha})\,
\varphi_{2\bar 4}^{}(1-x)\,\int_0^1dy\,
\frac{\varphi_{1\bar 2}^{}(y)}{(y-(1+\frac{1}{\alpha}(1-x)))^2}
\nonumber \\
& &\ \ \ \ \ \ -\alpha\int_0^1dx\,\varphi_{1\bar 4,p}^{}
(x\frac{\alpha}{1+\alpha})\,
\varphi_{1\bar 2}^{}(x)\,\int_0^1dy\,
\frac{\varphi_{2\bar 4}^{}(1-y)}{(y-(1+\alpha(1-x)))^2}.
\eea
\end{widetext}
\par
The incoming momentum $r_{1\bar{4}}^{}$ of the triangular diagram
of Fig. \rf{f9} is fixed by the total momentum of the external mesons
of the diagram of Fig. \rf{f8}(a) and not by the on-mass-shell
momentum of the intermediate state meson. The quantity $A$
explicitly depends on the ratio $\alpha$ of the momentum components
$r_{1\bar{2}-}^{}$ and $r_{2\bar{4}-}^{}$. Therefore, the effective
coupling constant that emerges from expression (\rf{5e4}) is
momentum dependent. For calculations related to bound state problems,
it is natural to fix $\alpha$ at the threshold of the two external
mesons, in which case $\alpha$, which is a Lorentz-invariant quantity
in two dimensions, takes the value
\be \lb{5e5}
\alpha|_{thresh.}^{}=\frac{M_{1\bar 2}^{}}{M_{2\bar 4}^{}}.
\ee
\par
The quantity $A$ is sensitive to the parity properties of the
related meson states. The parity of the meson spectrum alternates
between pseudoscalar and scalar states, the ground states
corresponding to pseudoscalars \cite{Callan:1975ps} (this is more
easily seen in the nonrelativistic limit in the axial gauge, where
the eigenfunctions alternate between space-symmetric and
space-antisymmetric functions). However, in the light-cone gauge the
parity transformation does not correspond to a simple kinematic
operation, since the light-cone gauge itself is not invariant
under that operation. Dynamical properties of wave functions are
generally needed to establish simple properties that are expected
to be deduced from parity invariance.
We point out here the main features of the quantity $A$ that should
be expected from parity invariance.
\par
If the three mesons of the triangular diagram of Fig. \rf{f9} were
all pseudoscalars, then in four-dimensional parity-invariant
theories the equivalent of $A_{tr}^{}$ should be zero. This is
not the case, however, in two dimensions, because of the existence
of the axial antisymmetric tensor $\varepsilon_{\mu\nu}^{}$, which
ensures, together with the external momenta $r_{1\bar{2}}^{}$
and $r_{2\bar{4}}^{}$ the nonvanishing of $A_{tr}^{}$. Vanishing
of the latter occurs when the two momenta become collinear, which
happens in particular at threshold. The verification of these 
properties is not, however, straightforward.
\par
Under the parity transformation, the ratio $\alpha$ transforms as
\be \lb{5e6}
\alpha=\frac{r_{1\bar{2}-}^{}}{r_{2\bar{4}-}^{}}\longrightarrow
\frac{r_{1\bar{2}+}^{}}{r_{2\bar{4}+}^{}}=
\frac{M_{1\bar 2}^{2}}{M_{2\bar 4}^{2}}
\frac{r_{2\bar{4}-}^{}}{r_{1\bar{2}-}^{}}=
\frac{M_{1\bar 2}^{2}}{M_{2\bar 4}^{2}}\,\frac{1}{\alpha}.
\ee
Considering that $A$ should be proportional to
$\varepsilon^{\mu\nu}r_{1\bar{2}\mu}^{}r_{2\bar{4}\nu}^{}
=\frac{1}{2}(M_{2\bar 4}^{2}\alpha-M_{1\bar 2}^{2}\frac{1}{\alpha})$,
one verifies that under the transformation (\rf{5e6}) the latter
tensor changes sign. This is reflected in the form of the equality
\be \lb{5e7}
A_p^{}\Big(\frac{M_{1\bar 2}^{2}}{M_{2\bar 4}^{2}}
\frac{1}{\alpha}\Big)=-A_p^{}(\alpha).
\ee
Because of the presence of the meson mass terms, this relation is
not manifest in Eq. (\rf{5e4}). This means that its verification
requires the use of the wave equations and other properties of the
wave functions. We have verified it in the particular case when
the quark 1 and the quark 4 have the same mass; this occurs in the
isospin limit, where for instance the quarks 1 and 4 are $u$ and $d$,
respectively. In that case $M_{1\bar 2}^{}=M_{2\bar 4}^{}$ and
a strong form of Eq. (\rf{5e7}) reduces to
$A_{p,1}^{}(\frac{1}{\alpha})=A_{p,2}^{}(\alpha)$.
The latter equation is then explicitly verified, taking into account
the facts that $\varphi_{2\bar 4}^{}(1-x)=\varphi_{1\bar 2}^{}(x)$
and $\varphi_{1\bar 4,p}^{}(1-x)=\varphi_{1\bar 4,p}^{}(x)$ for a
pseudoscalar state (cf. Ref. \cite{Callan:1975ps}, Eq. (31)). 
For the particular value
$\alpha=1$, still in the isospin limit case, corresponding to Eq.
(\rf{5e5}), one obtains $A_{p,1}^{}(1)=A_{p,2}^{}(1)$ and
Eq. (\rf{5e7}) implies vanishing of $A_p^{}(1)$ as expected.
\par
In the fully unequal mass case, the tensor
$\varepsilon^{\mu\nu}r_{1\bar{2}\mu}^{}r_{2\bar{4}\nu}^{}$
vanishes at the threshold value (\rf{5e5}) of $\alpha$. This means
that the triangle diagram vanishes in this limit when the
intermediate state $(1\bar 4)$ that is retained is the ground state.
To obtain a nonvanishing contribution, one has to retain in the
intermediate state series the next excited state, corresponding to
$p=1$, which is a scalar.
\par
The contribution of the complete diagram of Fig. \rf{f8}(a) can
be transcribed into the form of a contact term:
\be \lb{5e8}
K_{D1,tr,s,1}^{}=-\frac{1}{\pi N_c^{}}\Big(\frac{2\sigma}{\pi}\Big)^2
\,\frac{A_{1\bar 4,1;1\bar 2,2\bar 4}^2(\alpha)}
{(s-M_{1\bar 4,1}^2)},
\ee
where $\alpha$ is defined in Eq. (\rf{5e5}); 
the labels of $K$ refer to the direct channel $D1$, the
triangular diagram contributions in the $s$-channel and the first
excited intermediate state $(p=1$); the detailed meson content of
the triangular diagrams, represented by $A$, has also been indicated.
The value of $s$ is fixed at the threshold of the two external
mesons. Therefore, the whole contribution (\rf{5e8}) can be
considered as an effective constant contact term.
\par
Considering now the case of exchanged mesons, as in the diagrams
of Figs. \rf{f8}(b) and \rf{f6}(b), the intermediate meson momenta
take generally spacelike values, which do not allow a direct
off-mass-shell calculation of the triangle diagrams. In that case,
one should proceed through analytic continuation in the Mandelstam
variable $s$. The triangle diagrams being parts of a more
general scattering diagram, one should consider the value of $A$,
deduced at threshold in the timelike region, as a constant
scalar--two-pseudoscalar coupling constant, contributing to the
imaginary part of a dispersion integral, and proceed in the
generic equation (\rf{5e8}), to the analytic continuation from $s$
to $t$. Thus, for the diagram of Fig. \rf{f8}(b), one obtains
\bea \lb{5e9}
& &\hspace{-0.5 cm}K_{D1,tr,t,1}^{}=
-\frac{1}{\pi N_c^{}}\Big(\frac{2\sigma}{\pi}\Big)^2
\,\frac{A_{2\bar 2,1;2\bar 1,1\bar 2}(\alpha_1^{})
A_{2\bar 2,1;2\bar 4,4\bar 2}(\alpha_2^{})}  
{(t-M_{2\bar 2,1}^2)},\nonumber \\
& &\ \ \ \ \ \ \ \alpha_1^{}=\alpha_2^{}=1,
\eea
the value of $t$ being fixed at zero momentum transfer.
Here also the whole expression can be considered as a constant
effective contact term.  
\par
The total contribution of the contact terms in the direct channel
$D1$, appearing in the case of hidden flavors, is represented by
the sum of contributions (\rf{5e1}), (\rf{5e8}) and (\rf{5e9}):
\be \lb{5e10}
K_{D1}^{}=\widetilde{K}_{D1}^{}+K_{D1,tr,s,1}^{}+K_{D1,tr,t,1}^{}.
\ee
\par
Coming back to the recombination-channel case, the diagram of
Fig. \rf{f6}(b) [Eq. (\rf{4e2})] gives the contribution
\bea \lb{5e11}
& &K_{R,1\bar 3}^{}=-\frac{1}{\pi N_c^{}}\Big(\frac{2\sigma}{\pi}\Big)^2
\,\frac{A_{1\bar 3,1;1\bar 2,2\bar 3}(\alpha_1^{})
A_{1\bar 3,1;1\bar 4,4\bar 3}(\alpha_2^{})}  
{(t-M_{1\bar 3,1}^2)},\nonumber \\
& &\ \ \ \ \ \ \ \alpha_1^{}=\frac{M_{1\bar 2}^{}}{M_{3\bar 2}^{}},
\ \ \ \ \ \alpha_2^{}=\frac{M_{1\bar 4}^{}}{M_{3\bar 4}^{}},
\eea
$t$ being fixed in the forward scattering with the threshold value
of $s$.
A similar expression is also obtained for $K_{R,4\bar 2}^{}$
[Eq. (\rf{4e2})], with the intermediate state $(1\bar 3)$ replaced
by $(4\bar 2)$ and $t$ by $u$:
\bea \lb{5e12}
& &K_{R,4\bar 2}^{}=-\frac{1}{\pi N_c^{}}\Big(\frac{2\sigma}{\pi}\Big)^2
\,\frac{A_{4\bar 2,1;1\bar 2,4\bar 1}(\alpha_1^{})
A_{4\bar 2,1;3\bar 2,4\bar 3}(\alpha_2^{})}  
{(u-M_{4\bar 2,1}^2)},\nonumber \\
& &\ \ \ \ \ \ \ \alpha_1^{}=\frac{M_{1\bar 2}^{}}{M_{1\bar 4}^{}},
\ \ \ \ \ \alpha_2^{}=\frac{M_{3\bar 2}^{}}{M_{3\bar 4}^{}}.
\eea
\par
The two expressions can be considered, within the present
approximations, as constant contact terms.
\par
The above two contributions of the recombination channel remain
also valid in the hidden-flavor case, with the replacement of the
quark label 3 by 2. However, now, new types of diagram are present,
due to internal scattering inside quark-antiquark systems.
One such diagram is represented in Fig. \rf{f10}. 
\bfg 
\vspace*{0.5 cm}
\bc
\includegraphics[scale=0.6]{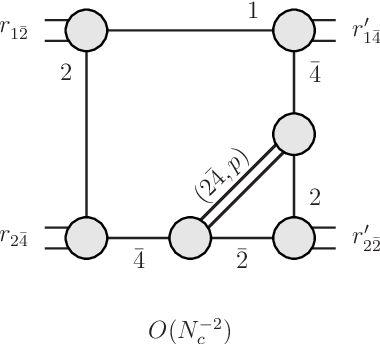}
\caption{Additional type of diagram in the recombination channel
in the hidden flavor case. The quark flavor labels are indicated
along the quark lines. The double line represents the propagator
of the intermediate meson $(2\bar 4)$ with quantum number $p$.}
\lb{f10} 
\ec
\efg
\par
This diagram is
of order $N_c^{-2}$ and, therefore, is subleading with respect to
the previously met recombination diagrams, which are of order
$N_c^{-1}$. 
A detailed calculation of the diagram with the methods described in
the present section shows that it actually vanishes in the limit of
the vanishing of the infrared cutoff.
\par
Concerning the direct channel $D2$ [Eq. (\rf{3e4})], which now
describes the scattering process 
$(1\bar 4)+(2\bar 2)\ \longrightarrow (1\bar 4)+(2\bar 2)$,
no new diagram emerges with respect to the case of four different
flavors.
\par

\section{Bound-state equation} \lb{s6}

Collecting all effective contact terms in the direct and recombination
channels, designated by $K_{D1}^{}$, $K_{D2}$, $K_{R1}^{}$ and 
$K_{R2}^{}$, respectively (with $K_{R1}^{}=K_{R2}^{}\equiv K_R^{}$)
[Eqs. (\rf{4e2}) and (\rf{5e10})],
and introducing the two-meson loop functions
$J_{1\bar 2,3\bar 4}^{}\equiv J_{D1}^{}$
and $J_{1\bar 4,3\bar 2}^{}\equiv J_{D2}^{}$, the unitarized
scattering amplitudes lead to the following bound state equation
\cite{Sazdjian:2025mqg}: 
\bea \lb{6e1}
& &1-iK_{D1}^{}J_{D1}^{}-iK_{D2}^{}J_{D2}^{}
-K_{D1}^{}J_{D1}^{}K_{D2}^{}J_{D2}^{}\nonumber \\
& &\  \ \ \ \ \ +K_{R1}^{}J_{D1}^{}K_{R2}^{}J_{D2}^{}=0.
\eea
\par
Below the two-meson threshold, for
$(M_{a\bar b}^{}-M_{c\bar d}^{})^2<s<(M_{a\bar b}^{}+M_{c\bar d}^{})^2$,
the loop function $J$ has the expression
\begin{widetext}
\be \lb{6e2}
J_{a\bar b,c\bar d}^{}(s,M_{a\bar{b}}^{},M_{c\bar{d}}^{})
=-\frac{i}{2\sqrt{-\lambda_{a\bar b,c\bar d}^{}(s)}}
\Big[1-\frac{2}{\pi}\arctan
\Big(\frac{\sqrt{(M_{a\bar b}^{}+M_{c\bar d}^{})^2-s}}
{\sqrt{s-(M_{a\bar b}^{}-M_{c\bar d}^{})^2}}\Big)\Big],
\ee
\end{widetext}
with
\be \lb{6e3}
\lambda_{a\bar b,c\bar d}^{}(s)=
\Big(s-(M_{a\bar{b}}^{}+M_{c\bar{d}}^{})^2\Big)
\,\Big(s-(M_{a\bar{b}}^{}-M_{c\bar{d}}^{})^2\Big).
\ee
In the vicinity of the two-meson threshold, the arctangent function
in expression (\rf{6e2}) could be neglected in first approximation.
\par
We now briefly discuss the main qualitative aspects of Eq. (\rf{6e1})
in relation with the two categories of system that we have considered:
systems with four different flavors and systems with hidden flavors.
\par
We have seen that in systems with four different flavors, the contact
terms $K_{D1}^{}$ and $K_{D2}^{}$ vanish at their leading order
$N_c^{-2}$. One remains with the only recombination-channel contact
term $K_R^{}$, which is of order $N_c^{-1}$. Equation (\rf{6e1})
takes the form
\be \lb{6e4}
1+K_{R}^{}J_{D1}^{}K_{R}^{}J_{D2}^{}=0,
\ee
which has always a solution, irrespective of the sign of $K_R^{}$.
\par
In systems with hidden flavors, the direct-channel contact term
$K_{D2}^{}$ is null, since it does not receive any new contribution
with respect to the previous case (cf. last paragraph of
Sec. \rf{s5}). It is only the contact term $K_{D1}^{}$, which is
of order $N_c^{-1}$, that is nonvanishing [Eq. (\rf{5e10})].
Equation (\rf{6e1}) takes the form
\be \lb{6e5}
1-iK_{D1}^{}J_{D1}^{}+K_{R}^{}J_{D1}^{}K_{R}^{}J_{D2}^{}=0.
\ee
The effect of the direct-channel contribution depends on the sign
of $K_{D1}$. A positive sign enforces the bound state formation,
already entailed by the recombination-channel contribution. A
negative sign contributes to the weakening of the last mechanism.
The consideration of the three terms composing $K_{D1}^{}$,
Eq. (\rf{5e10}), shows that $\widetilde{K}_{D1}^{}$ [Eq. (\rf{5e1})]
is positive, $K_{D1,tr,s,1}^{}$ [Eq. (\rf{5e8})] is generally
negative for values of $s$ near the two-meson threshold, and
$K_{D1,tr,t,1}^{}$ is generally positive for small values of $|t|$.
$K_{D1}^{}$ is predominantly positive and acts in the same direction
as $K_R^2$.
\par
Preliminary quantitative evaluations of the contact terms $K_R^{}$
and $K_{D1}^{}$ in various cases show that the contributions
coming from the direct channel $D1$ in the hidden-flavor case
remain at a secondary level with respect to the contributions
of the recombination channel, which determine the main properties
of the resulting bound state.
\par
A detailed numerical analysis of Eqs. (\rf{6e4}) and (\rf{6e5})
will be presented in a separate work.
\par

\section{Doubly-open flavors} \lb{s7}

In this section, we consider systems involving doubly-open flavors,
like $cc$ or $bb$. The specifity of such systems is that they involve
only one channel, since direct and recombination channels become
identical. Designating the quark 3 also by 1, the process reduces
to the following one:
\be \lb{7e1}
(1\bar 2)+(1\bar 4)\ \longrightarrow (1\bar 2)+(1\bar 4).
\ee
\par
At first sight, one would proceed by developing a single-channel
formalism, imposing, on the other hand, an antisymmetrization
condition on the two quarks 1. Since spin degrees of freedom are
absent in the present two-dimensional formalism, the latter condition
applies only to the color degrees of freedom.
\par
This approach meets, however, a few difficulties, related to the
fact that the color interactions do not allow, in general, formulation
of single-channel integral equations for the Green's functions. They
naturally introduce couplings to other color sectors, which imply
at the end, in the color-singlet sector, the emergence of coupled
channels, where the initial single-channel antisymmetrization
condition is destroyed.
\par
To cure that difficulty, one should first maintain the quarks 1 and 3
as distinct, then keeping only, in the kernels of the Green's
function integral equation \cite{Sazdjian:2025mqg}, prior to its
color-tensor decomposition, symmetrized forms of the contributions
of the interaction terms related to quarks 1 and 3; for instance,
the interaction parts $k_{1\bar 2}^{}$ and $k_{3\bar 2}^{}$ [Eq.
(\rf{3e5})] should appear, after removing the nonsymmetric part, in
the symmetrized form $k_{1\bar 2}^{}+k_{3\bar 2}^{}$. 
It is only after that operation that quark 3 can be converted
into quark 1. This procedure then allows preservation of a
single-channel formalism. The resulting bound state should then
have the structure of a diquark-antidiquark system in the
antisymmetric representation of each of the subsystems. The drawback
of that procedure is that one has to rewrite a new integral equation
for the Green's function.
\par
One may, however, circumvent the above complications by solving the
bound state equation with the same coupled-channel formalism as
before, by considering in the main part of the formalism the two
quarks 1 and 3 as distinct, but having the same mass, and selecting
at the end the solutions that satisfy the antisymmetrization condition.
\par
Ignoring the particular case of a simultaneous
occurrence of a hidden-channel, the bound-state equation to be
considered is Eq. (\rf{6e4}), in which the two direct channels are
identical with the implication that $J_{D1}^{}=J_{D2}^{}=J_D^{}$:
\be \lb{7e2}
1+K_{R}^{}J_{D}^{}K_{R}^{}J_{D}^{}=
(1-iK_R^{}J_D^{})\,(1+iK_R^{}J_D^{})=0.
\ee
This equation, like (\rf{6e4}), has always a solution. It can be
shown (this will be presented in a separate work), in relation with
the coupling constants of the bound state with the meson clusters,
that the antisymmetrization condition is satisfied with only
negative values of $K_R^{}$. This entails that solutions of Eq.
(\rf{7e2}) with positive values of $K_R^{}$ should not be retained.
\par

\section{Conclusion} \lb{s8}

In spite of its limited applicability domain, two-dimensional QCD,
accompanied by large-$N_c^{}$ considerations, offers an explicit
theoretical insight into the mechanism that governs the
transformation of the space of confined quarks and gluons into
the space of observable mesons. A systematic use of an infrared
cutoff and of its ultimate vanishing allows us to check that
quarks and gluons disappear from observable quantities in favor of
the appearance of meson states interacting through contact terms
and meson exchanges.
\par
The present work completes the main outcome obtained in Ref.
\cite{Sazdjian:2025mqg} about meson-meson scattering and emergence
of tetraquark bound states in two-dimensional QCD, by also
including the cases of hidden flavors and doubly-open flavors,
and determining with precision generally involved contact terms.
\par


\begin{acknowledgments}
The author thanks Wolfgang Lucha, Dmitri Melikhov and Bachir
Moussallam for stimulating discussions on the subject.
The figures were drawn with the aid of the package Axodraw2
\cite{Collins:2016aya}.
\end{acknowledgments}


\appendix*

\section{Coefficients of the contact-term-contributing diagrams in
the direct channels} \lb{sa1}

We present in this appendix the details of the calculations of the
contributions of gluon propagators in the case of direct-channel
diagrams. Most of the details are presented in Appendix A of Ref. 
\cite{Sazdjian:2025mqg}. Here we further concentrate on the
structure of the meson wave functions that are present in the
diagrams and that are needed for the evaluation of the final
finite contact terms $K_D^{}$.
\par
A generic form of the integrals with $n$ ($n\ge 2$) gluon
propagators, after changes of variables by translation, is the
following:
\begin{widetext}
\be \lb{a1e1}
I_n^{}(q)=\int \Big(\prod_{i=1}^{n-1}\frac{dk_i^{}}{2\pi}
\frac{1}{(k_i^2+\lambda^2)}\Big)\,
\frac{f(k_1^{},k_2^{},\ldots,k_{n-1}^{})}{\big((q-k_1^{}-k_2^{}
-\cdots -k_{n-1}^{})^2+\lambda^2\big)},
\ee
\end{widetext}
where $q$ is the momentum transfer between an ingoing meson and
an outgoing one, of the form $q=r_{1\bar 2}'-r_{1\bar 2}^{}$.
To simplify the notation, we have omitted from the variables the
light-cone $-$ index. $f$ is a residue, essentially composed of
meson wave functions that are present in the diagram; in many cases,
it may depend only on a smaller number of arguments than indicated.
\par
After the integrations with respect to the components $k_{i,+}$ are
done and the contributions of the meson wave functions are taken
into account, the diagrams that are involved in the direct-channel
processes become factorized with a damping power of $\Lambda$
[Eq. (\rf{2e2})] that requires the evaluation of the gluon propagator
contributions to their leading divergent power in $\Lambda$; the
regular parts of the gluon propagators become multiplied with
vanishing powers of $\Lambda$ and hence can be omitted in the
calculations. In Ref. \cite{Sazdjian:2025mqg}, the calculation
of $I_n^{}$ was presented without the presence of a residue
(i.e., $f=1$). In that case, one finds
\be \lb{a1e2}
I_n^{}(q)=\frac{1}{(2\lambda)^{n-1}}\frac{n}{(q^2+(n\lambda)^2)}.
\ee
However, since the limit $\lambda\rightarrow 0$ has to be taken at
the end, one has also to take into account the equivalence relation
\be \lb{a1e3}
\Big(\frac{n\lambda}{q^2+(n\lambda)^2}\Big)
_{\stackrel{{\displaystyle\ =\ }}
{\lambda\rightarrow 0}}\,
\pi\delta(q)_{\stackrel{{\displaystyle\ =\ }}
{\lambda\rightarrow 0}}\Big(\frac{\lambda}{q^2+\lambda^2}\Big),
\ee
to evaluate the effect of the factor $n$ appearing with $\lambda$.
The expression of $I_n^{}$ becomes
\be \lb{a1e4}
I_n^{}(q)=\frac{1}{(2\lambda)^{n-1}}\frac{1}{(q^2+\lambda^2)}.
\ee
\par
In the presence of a residue $f$, one has to replace at each step
of integration the corresponding argument of $f$ by its value at 
the pole. In our problem, the number of gluon propagators does
not exceed four. We present the explicit expressions of $I_n^{}$
for the cases of interest, $n=2,\,3$ and $4$.
\bea
\lb{a1e5}
& &I_2^{}(q)=\frac{1}{(2\lambda)}\frac{1}{(q^2+\lambda^2)}
\frac{1}{2}\Big(\,f(0)+f(q)\,\Big),\\
\lb{a1e6}
& &I_3^{}(q)=\frac{1}{(2\lambda)^2}\frac{1}{(q^2+\lambda^2)}
\frac{1}{3}\Big(\,f(0,0)+f(q,0)\nonumber \\
& &\ \ \ \ \ \ \ \ \ \ \ \ \ +f(0,q)\,\Big),\\
\lb{a1e7}
& &I_4^{}(q)=\frac{1}{(2\lambda)^3}\frac{1}{(q^2+\lambda^2)}
\frac{1}{4}\Big(\,f(0,0,0)+f(q,0,0)\nonumber \\
& &\ \ \ \ \ \ \ \ \ +f(0,q,0)+f(0,0,q)\,\Big).
\eea 
\par
A particular remark concerns diagrams containing meson propagators
as intermediate-state contributions, as in Fig. \rf{f2}. The
meson propagators do not contain $\Lambda$ factors in their
denominators (cf. Eq. (\rf{2e11})). However, they recover
such factors when integrations on the $+$ component of the momenta
of the quark propagators are done. Therefore, in the limit
$\Lambda\rightarrow\infty$, the meson propagators, like the quark
propagators, disappear, leaving sums of the type
$\sum_n\varphi_n(k_-^{})\varphi_n^{}(k_-^{\prime})$, that yield
delta functions on account of the completeness property of the meson
wave functions.
\par
The detailed expressions of the diagrams of the four categories
(a), (e), (d), (b), taking into account the definitions introduced 
in Sec. \rf{s3}, starting from Eqs. (\rf{3e9})-(\rf{3e13}), can be
reconstituted from Tables \rf{t1}-\rf{t4}, respectively.
\par
\begin{table*}[ht]
\bc
\caption{Coefficients $c$ and $b$ for the diagrams of category (a),
Eq. (\rf{3e9}); the factor $G_0$ has been omitted from the
definition of the diagrams. The numbers in the brackets
correspond to the group definitions, Eqs. (\rf{3e18})-(\rf{3e19}).
\\ \lb{t1}}
\begin{tabular}{|c|c|c||c|c|c||c|c|c|} \hline
diagr. & $c$ & $b\times$groups & diagr. & $c$ & $b\times$groups
& diagr. & $c$ & $b\times$groups \\ 
\hline \hline
$k_{1\bar 4}^{}k_{3\bar 2}^{}$ & $1$ & $\frac{1}{2}([2]+[4])$ &
$k_{\bar 2\bar 4}^{}k_{1\bar 4}^{}k_{3\bar 2}^{}$ & $-\frac{1}{2}$ &
$\frac{1}{3}([1]+[2]+[4])$ &
$k_{\bar 2\bar 4}^{}k_{1\bar 4}^{}k_{3\bar 2}^{}k_{\bar 2\bar 4}^{}$ &
$\frac{1}{4}$ & $\frac{2}{4}[1]+\frac{1}{4}([2]+[4])$ \\
\hline
$k_{13}^{}k_{1\bar 4}^{}k_{3\bar 2}^{}$ & $-\frac{1}{2}$ &
$\frac{1}{3}([2]+[3]+[4])$ &
$k_{1\bar 4}^{}k_{3\bar 2}^{}k_{\bar 2\bar 4}^{}$ & $-\frac{1}{2}$ &
$\frac{1}{3}([1]+[2]+[4])$ &
$k_{13}^{}k_{1\bar 4}^{}k_{3\bar 2}^{}k_{13}^{}$ &
$\frac{1}{4}$ & $\frac{1}{4}[2]+\frac{2}{4}[3]+\frac{1}{4}[4]$ \\
\hline
$k_{1\bar 4}^{}k_{3\bar 2}^{}k_{13}^{}$ & $-\frac{1}{2}$ &
$\frac{1}{3}([2]+[3]+[4])$ &
$k_{13}^{}k_{1\bar 4}^{}k_{3\bar 2}^{}k_{\bar 2\bar 4}^{}$ &
$\frac{1}{4}$ & $\frac{1}{4}([1]+[2]+[3]+[4])$ &
$k_{\bar 2\bar 4}^{}k_{1\bar 4}^{}k_{3\bar 2}^{}k_{13}^{}$ &
$\frac{1}{4}$ & $\frac{1}{4}([1]+[2]+[3]+[4])$ \\
\hline
\end{tabular}
\ec
\end{table*}
\begin{table*}[ht]
\bc
\caption{Coefficients $c$ and $b$ for the diagrams of category (e),
Eq. (\rf{3e13}). \\ \lb{t2}}
\vspace{0.25 cm}
\begin{tabular}{|c|c|c||c|c|c||c|c|c|} \hline
diagr. & $c$ & $b\times$groups & diagr. & $c$ & $b\times$groups
& diagr. & $c$ & $b\times$groups \\ 
\hline \hline
$k_{13}^{}k_{13}^{}$ & $\frac{1}{2}$ & $1[3]$ &
$k_{1\bar 4}^{}k_{\bar 2\bar 4}^{}$ & $-\frac{1}{2}$ &
$\frac{1}{2}([1]+[2])$ &
$k_{\bar 2\bar 4}^{}k_{1\bar 4}^{}k_{13}^{}$ &
$\frac{1}{4}$ & $\frac{1}{3}([1]+[2]+[3])$ \\
\hline
$k_{\bar 2\bar 4}^{}k_{\bar 2\bar 4}^{}$ & $\frac{1}{2}$ &
$1[1]$ &
$k_{3\bar 2}^{}k_{\bar 2\bar 4}^{}$ & $-\frac{1}{2}$ &
$\frac{1}{2}([1]+[4])$ &
$k_{\bar 2\bar 4}^{}k_{1\bar 4}^{}k_{\bar 2\bar 4}^{}$ &
$\frac{1}{4}$ & $\frac{2}{3}[1]+\frac{1}{3}[2]$ \\
\hline
$k_{13}^{}k_{\bar 2\bar 4}^{}$ & $1$ &
$\frac{1}{2}([1]+[3])$ &
$k_{\bar 2\bar 4}^{}k_{1\bar 4}^{}$ &
$-\frac{1}{2}$ & $\frac{1}{2}([1]+[2])$ &
$k_{13}^{}k_{3\bar 2}^{}k_{13}^{}$ &
$\frac{1}{4}$ & $\frac{2}{3}[3]+\frac{1}{3}[4]$ \\
\hline
$k_{13}^{}k_{1\bar 4}^{}$ & $-\frac{1}{2}$ & $\frac{1}{2}([2]+[3])$ &
$k_{\bar 2\bar 4}^{}k_{3\bar 2}^{}$ & $-\frac{1}{2}$ &
$\frac{1}{2}([1]+[4])$ &
$k_{\bar 2\bar 4}^{}k_{3\bar 2}^{}k_{13}^{}$ &
$\frac{1}{4}$ & $\frac{1}{3}([1]+[2]+[4])$ \\
\hline
$k_{1\bar 4}^{}k_{13}^{}$ & $-\frac{1}{2}$ &
$\frac{1}{2}([2]+[3])$ &
$k_{13}^{}k_{1\bar 4}^{}k_{13}^{}$ & $\frac{1}{4}$ &
$\frac{1}{3}[2]+\frac{2}{3}[3]$ &
$k_{\bar 2\bar 4}^{}k_{3\bar 2}^{}k_{\bar 2\bar 4}^{}$ &
$\frac{1}{4}$ & $\frac{1}{3}[1]+\frac{2}{3}[4]$ \\
\hline
$k_{13}^{}k_{3\bar 2}^{}$ & $-\frac{1}{2}$ &
$\frac{1}{2}([3]+[4])$ &
$k_{13}^{}k_{1\bar 4}^{}k_{\bar 2\bar 4}^{}$ &
$\frac{1}{4}$ & $\frac{1}{3}([1]+[2]+[3])$ &
$k_{13}^{}k_{3\bar 2}^{}k_{\bar 2\bar 4}^{}$ &
$\frac{1}{4}$ & $\frac{1}{3}([1]+[3]+[4])$ \\
\hline
$k_{3\bar 2}^{}k_{13}^{}$ & $-\frac{1}{2}$ &
$\frac{1}{2}([3]+[4])$ & & & & & & \\
\hline
\end{tabular}
\ec
\end{table*}
\begin{table*}[ht]
\bc
\caption{Coefficients $c$ and $b$ for the diagrams of category (d),
Eq. (\rf{3e12}). \\ \lb{t3}}   
\vspace{0.25 cm}
\begin{tabular}{|c|c|c||c|c|c||c|c|c|} \hline
diagr. & $c$ & $b\times$groups & diagr. & $c$ & $b\times$groups
& diagr. & $c$ & $b\times$groups \\ 
\hline \hline
$G_{1\bar 4,0}^{}4\widetilde{\mathcal{T}}_{1\bar 4}^{}$ &
$1$ & $1[2]$ &
$G_{1\bar 4,0}^{}4\widetilde{\mathcal{T}}_{1\bar 4}^{}k_{13}^{}$ &
$-\frac{1}{2}$ & $1[3]$ &
$k_{13}^{}
G_{1\bar 4,0}^{}4\widetilde{\mathcal{T}}_{1\bar 4}^{}
k_{\bar 2\bar 4}^{}$ &
$\frac{1}{4}$ & $\frac{1}{2}([1]+[3])$ \\
\hline
$G_{3\bar 2,0}^{}4\widetilde{\mathcal{T}}_{3\bar 2}^{}$ & $1$ &
$1[4]$ &
$G_{1\bar 4,0}^{}4\widetilde{\mathcal{T}}_{1\bar 4}^{}
k_{\bar 2\bar 4}^{}$ & $-\frac{1}{2}$ & $1[1]$ &
$k_{\bar 2\bar 4}^{}
G_{1\bar 4,0}^{}4\widetilde{\mathcal{T}}_{1\bar 4}^{}
k_{\bar 2\bar 4}^{}$ & $\frac{1}{4}$ & $1[1]$ \\
\hline
$k_{13}^{}G_{1\bar 4,0}^{}4\widetilde{\mathcal{T}}_{1\bar 4}^{}$ &
$-\frac{1}{2}$ & $1[3]$ &
$G_{3\bar 2,0}^{}4\widetilde{\mathcal{T}}_{3\bar 2}^{}k_{13}^{}$ &
$-\frac{1}{2}$ & $1[3]$ &
$k_{13}^{}G_{3\bar 2,0}^{}4\widetilde{\mathcal{T}}_{3\bar 2}^{}
k_{13}^{}$ & $\frac{1}{4}$ & $1[3]$ \\
\hline
$k_{\bar 2\bar 4}^{}
G_{1\bar 4,0}^{}4\widetilde{\mathcal{T}}_{1\bar 4}^{}$ &
$-\frac{1}{2}$ & $1[1]$ &
$G_{3\bar 2,0}^{}4\widetilde{\mathcal{T}}_{3\bar 2}^{}
k_{\bar 2\bar 4}^{}$ & $-\frac{1}{2}$ & $1[1]$ &
$k_{\bar 2\bar 4}^{}
G_{3\bar 2,0}^{}4\widetilde{\mathcal{T}}_{3\bar 2}^{}k_{13}^{}$ &
$\frac{1}{4}$ & $\frac{1}{2}([1]+[3])$ \\
\hline
$k_{13}^{}G_{3\bar 2,0}^{}4\widetilde{\mathcal{T}}_{3\bar 2}^{}$ &
$-\frac{1}{2}$ & $1[3]$ &
$k_{13}^{}G_{1\bar 4,0}^{}4\widetilde{\mathcal{T}}_{1\bar 4}^{}
k_{13}^{}$ & $\frac{1}{4}$ & $1[3]$ &
$k_{13}^{}G_{3\bar 2,0}^{}4\widetilde{\mathcal{T}}_{3\bar 2}^{}
k_{\bar 2\bar 4}^{}$ & $\frac{1}{4}$ & $\frac{1}{2}([1]+[3])$ \\
\hline
$k_{\bar 2\bar 4}^{}
G_{3\bar 2,0}^{}4\widetilde{\mathcal{T}}_{3\bar 2}^{}$ &
$-\frac{1}{2}$ & $1[1]$ &
$k_{\bar 2\bar 4}^{}
G_{1\bar 4,0}^{}4\widetilde{\mathcal{T}}_{1\bar 4}^{}k_{13}^{}$ &
$\frac{1}{4}$ & $\frac{1}{2}([1]+[3])$ &
$k_{\bar 2\bar 4}^{}
G_{3\bar 2,0}^{}4\widetilde{\mathcal{T}}_{3\bar 2}^{}
k_{\bar 2\bar 4}^{}$ &
$\frac{1}{4}$ & $1[1]$ \\
\hline
\end{tabular}
\ec
\end{table*}
\begin{table*}
\bc
\caption{Coefficients $c$ and $b$ for the diagrams of category (b),
Eq. (\rf{3e10}). \\ \lb{t4}}   
\begin{tabular}{|c|c|c||c|c|c||c|c|c|} \hline
diagr. & $c$ & $b\times$groups & diagr. & $c$ & $b\times$groups
& diagr. & $c$ & $b\times$groups \\ 
\hline \hline
$k_{1\bar 4}^{}
G_{3\bar 2,0}^{}4\widetilde{\mathcal{T}}_{3\bar 2}^{}$ &
$2$ & $1[2]$ &
$k_{13}^{}k_{3\bar 2}^{}
G_{1\bar 4,0}^{}4\widetilde{\mathcal{T}}_{1\bar 4}^{}$ &
$-1$ & $\frac{1}{2}([3]+[4])$ &
$k_{\bar 2\bar 4}^{}k_{1\bar 4}^{}
G_{3\bar 2,0}^{}4\widetilde{\mathcal{T}}_{3\bar 2}^{}k_{13}^{}$ &
$\frac{1}{2}$ & $\frac{1}{3}([1]+[2]+[3])$ \\
\hline
$k_{3\bar 2}^{}
G_{1\bar 4,0}^{}4\widetilde{\mathcal{T}}_{1\bar 4}^{}$ &
$2$ & $1[4]$ &
$k_{\bar 2\bar 4}^{}k_{3\bar 2}^{}
G_{1\bar 4,0}^{}4\widetilde{\mathcal{T}}_{1\bar 4}^{}$ &
$-1$ & $\frac{1}{2}([1]+[4])$ &
$k_{13}^{}k_{3\bar 2}^{}
G_{1\bar 4,0}^{}4\widetilde{\mathcal{T}}_{1\bar 4}^{}k_{13}^{}$ &
$\frac{1}{2}$ & $\frac{2}{3}[3]+\frac{1}{3}[4]$ \\
\hline
$k_{13}^{}k_{1\bar 4}^{}
G_{3\bar 2,0}^{}4\widetilde{\mathcal{T}}_{3\bar 2}^{}$ &
$-1$ & $\frac{1}{2}([2]+[3])$ &
$k_{3\bar 2}^{}
G_{1\bar 4,0}^{}4\widetilde{\mathcal{T}}_{1\bar 4}^{}k_{13}^{}$ &
$-1$ & $\frac{1}{2}([3]+[4])$ &
$k_{\bar 2\bar 4}^{}k_{1\bar 4}^{}
G_{3\bar 2,0}^{}4\widetilde{\mathcal{T}}_{3\bar 2}^{}
k_{\bar 2\bar 4}^{}$ &
$\frac{1}{2}$ & $\frac{2}{3}[1]+\frac{1}{3}[2]$ \\
\hline
$k_{\bar 2\bar 4}^{}k_{1\bar 4}^{}
G_{3\bar 2,0}^{}4\widetilde{\mathcal{T}}_{3\bar 2}^{}$ &
$-1$ & $\frac{1}{2}([1]+[2])$ &
$k_{3\bar 2}^{}
G_{1\bar 4,0}^{}4\widetilde{\mathcal{T}}_{1\bar 4}^{}
k_{\bar 2\bar 4}^{}$ & $-1$ & $\frac{1}{2}([1]+[4])$ &
$k_{\bar 2\bar 4}^{}k_{3\bar 2}^{}
G_{1\bar 4,0}^{}4\widetilde{\mathcal{T}}_{1\bar 4}^{}k_{13}^{}$ &
$\frac{1}{2}$ & $\frac{1}{3}([1]+[3]+[4])$ \\
\hline
$k_{1\bar 4}^{}
G_{3\bar 2,0}^{}4\widetilde{\mathcal{T}}_{3\bar 2}^{}k_{13}^{}$ &
$-1$ & $\frac{1}{2}([2]+[3])$ &
$k_{13}^{}k_{1\bar 4}^{}
G_{3\bar 2,0}^{}4\widetilde{\mathcal{T}}_{3\bar 2}^{}
k_{13}^{}$ & $\frac{1}{2}$ & $\frac{1}{3}[2]+\frac{2}{3}[3]$ &
$k_{13}^{}k_{3\bar 2}^{}
G_{1\bar 4,0}^{}4\widetilde{\mathcal{T}}_{1\bar 4}^{}
k_{\bar 2\bar 4}^{}$ & $\frac{1}{2}$ &
$\frac{1}{3}([1]+[3]+[4])$ \\
\hline
$k_{1\bar 4}^{}
G_{3\bar 2,0}^{}4\widetilde{\mathcal{T}}_{3\bar 2}^{}
k_{\bar 2\bar 4}^{}$ &
$-1$ & $\frac{1}{2}([1]+[2])$ &
$k_{13}^{}k_{1\bar 4}^{}
G_{3\bar 2,0}^{}4\widetilde{\mathcal{T}}_{3\bar 2}^{}
k_{\bar 2\bar 4}^{}$ &
$\frac{1}{2}$ & $\frac{1}{3}([1]+[2]+[3])$ &
$k_{\bar 2\bar 4}^{}k_{3\bar 2}^{}
G_{1\bar 4,0}^{}4\widetilde{\mathcal{T}}_{1\bar 4}^{}
k_{\bar 2\bar 4}^{}$ &
$\frac{1}{2}$ & $\frac{2}{3}[1]+\frac{1}{3}[4]$ \\
\hline
\end{tabular}
\ec
\end{table*}
\par


\begin{thebibliography}{9}%
\makeatletter
\providecommand \@ifxundefined [1]{%
 \@ifx{#1\undefined}
}%
\providecommand \@ifnum [1]{%
 \ifnum #1\expandafter \@firstoftwo
 \else \expandafter \@secondoftwo
 \fi
}%
\providecommand \@ifx [1]{%
 \ifx #1\expandafter \@firstoftwo
 \else \expandafter \@secondoftwo
 \fi
}%
\providecommand \natexlab [1]{#1}%
\providecommand \enquote  [1]{``#1''}%
\providecommand \bibnamefont  [1]{#1}%
\providecommand \bibfnamefont [1]{#1}%
\providecommand \citenamefont [1]{#1}%
\providecommand \href@noop [0]{\@secondoftwo}%
\providecommand \href [0]{\begingroup \@sanitize@url \@href}%
\providecommand \@href[1]{\@@startlink{#1}\@@href}%
\providecommand \@@href[1]{\endgroup#1\@@endlink}%
\providecommand \@sanitize@url [0]{\catcode `\\12\catcode `\$12\catcode
  `\&12\catcode `\#12\catcode `\^12\catcode `\_12\catcode `\%12\relax}%
\providecommand \@@startlink[1]{}%
\providecommand \@@endlink[0]{}%
\providecommand \url  [0]{\begingroup\@sanitize@url \@url }%
\providecommand \@url [1]{\endgroup\@href {#1}{\urlprefix }}%
\providecommand \urlprefix  [0]{URL }%
\providecommand \Eprint [0]{\href }%
\providecommand \doibase [0]{https://doi.org/}%
\providecommand \selectlanguage [0]{\@gobble}%
\providecommand \bibinfo  [0]{\@secondoftwo}%
\providecommand \bibfield  [0]{\@secondoftwo}%
\providecommand \translation [1]{[#1]}%
\providecommand \BibitemOpen [0]{}%
\providecommand \bibitemStop [0]{}%
\providecommand \bibitemNoStop [0]{.\EOS\space}%
\providecommand \EOS [0]{\spacefactor3000\relax}%
\providecommand \BibitemShut  [1]{\csname bibitem#1\endcsname}%
\let\auto@bib@innerbib\@empty
\bibitem [{\citenamefont {Sazdjian}(2025)}]{Sazdjian:2025mqg}%
  \BibitemOpen
  \bibfield  {author} {\bibinfo {author} {\bibfnamefont {H.}~\bibnamefont
  {Sazdjian}},\ }\bibfield  {title} {\bibinfo {title} {{Meson scattering and
  tetraquarks in two-dimensional QCD}},\ }\href
  {https://doi.org/10.1103/fnk2-jj72} {\bibfield  {journal} {\bibinfo
  {journal} {Phys. Rev. D}\ }\textbf {\bibinfo {volume} {112}},\ \bibinfo
  {pages} {054029} (\bibinfo {year} {2025})},\ \Eprint
  {https://arxiv.org/abs/2504.19809} {arXiv:2504.19809 [hep-ph]} \BibitemShut
  {NoStop}%
\bibitem [{\citenamefont {'t~Hooft}(1974{\natexlab{a}})}]{'tHooft:1973jz}%
  \BibitemOpen
  \bibfield  {author} {\bibinfo {author} {\bibfnamefont {G.}~\bibnamefont
  {'t~Hooft}},\ }\bibfield  {title} {\bibinfo {title} {{A planar diagram theory
  for strong interactions}},\ }\href
  {https://doi.org/10.1016/0550-3213(74)90154-0} {\bibfield  {journal}
  {\bibinfo  {journal} {Nucl. Phys. B}\ }\textbf {\bibinfo {volume} {72}},\
  \bibinfo {pages} {461} (\bibinfo {year} {1974}{\natexlab{a}})}\BibitemShut
  {NoStop}%
\bibitem [{\citenamefont {'t~Hooft}(1974{\natexlab{b}})}]{'tHooft:1974hx}%
  \BibitemOpen
  \bibfield  {author} {\bibinfo {author} {\bibfnamefont {G.}~\bibnamefont
  {'t~Hooft}},\ }\bibfield  {title} {\bibinfo {title} {{A two-dimensional model
  for mesons}},\ }\href {https://doi.org/10.1016/0550-3213(74)90088-1}
  {\bibfield  {journal} {\bibinfo  {journal} {Nucl. Phys. B}\ }\textbf
  {\bibinfo {volume} {75}},\ \bibinfo {pages} {461} (\bibinfo {year}
  {1974}{\natexlab{b}})}\BibitemShut {NoStop}%
\bibitem [{\citenamefont {Callan}\ \emph {et~al.}(1976)\citenamefont {Callan},
  \citenamefont {Coote},\ and\ \citenamefont {Gross}}]{Callan:1975ps}%
  \BibitemOpen
  \bibfield  {author} {\bibinfo {author} {\bibfnamefont {C.~G.}\ \bibnamefont
  {Callan}, \bibfnamefont {Jr.}}, \bibinfo {author} {\bibfnamefont
  {N.}~\bibnamefont {Coote}},\ and\ \bibinfo {author} {\bibfnamefont {D.~J.}\
  \bibnamefont {Gross}},\ }\bibfield  {title} {\bibinfo {title}
  {{Two-dimensional Yang-Mills theory: a model of quark confinement}},\ }\href
  {https://doi.org/10.1103/PhysRevD.13.1649} {\bibfield  {journal} {\bibinfo
  {journal} {Phys. Rev. D}\ }\textbf {\bibinfo {volume} {13}},\ \bibinfo
  {pages} {1649} (\bibinfo {year} {1976})}\BibitemShut {NoStop}%
\bibitem [{\citenamefont {Einhorn}(1976)}]{Einhorn:1976uz}%
  \BibitemOpen
  \bibfield  {author} {\bibinfo {author} {\bibfnamefont {M.~B.}\ \bibnamefont
  {Einhorn}},\ }\bibfield  {title} {\bibinfo {title} {{Form-factors and deep
  inelastic scattering in two-dimensional Quantum Chromodynamics}},\ }\href
  {https://doi.org/10.1103/PhysRevD.14.3451} {\bibfield  {journal} {\bibinfo
  {journal} {Phys. Rev. D}\ }\textbf {\bibinfo {volume} {14}},\ \bibinfo
  {pages} {3451} (\bibinfo {year} {1976})}\BibitemShut {NoStop}%
\bibitem [{\citenamefont {Einhorn}\ \emph {et~al.}(1977)\citenamefont
  {Einhorn}, \citenamefont {Nussinov},\ and\ \citenamefont
  {Rabinovici}}]{Einhorn:1976ax}%
  \BibitemOpen
  \bibfield  {author} {\bibinfo {author} {\bibfnamefont {M.~B.}\ \bibnamefont
  {Einhorn}}, \bibinfo {author} {\bibfnamefont {S.}~\bibnamefont {Nussinov}},\
  and\ \bibinfo {author} {\bibfnamefont {E.}~\bibnamefont {Rabinovici}},\
  }\bibfield  {title} {\bibinfo {title} {{Meson scattering in Quantum
  Chromodynamics in two-dimensions}},\ }\href
  {https://doi.org/10.1103/PhysRevD.15.2282} {\bibfield  {journal} {\bibinfo
  {journal} {Phys. Rev. D}\ }\textbf {\bibinfo {volume} {15}},\ \bibinfo
  {pages} {2282} (\bibinfo {year} {1977})}\BibitemShut {NoStop}%
\bibitem [{\citenamefont {Witten}(1979)}]{Witten:1979kh}%
  \BibitemOpen
  \bibfield  {author} {\bibinfo {author} {\bibfnamefont {E.}~\bibnamefont
  {Witten}},\ }\bibfield  {title} {\bibinfo {title} {{Baryons in the $1/N$
  expansion}},\ }\href {https://doi.org/10.1016/0550-3213(79)90232-3}
  {\bibfield  {journal} {\bibinfo  {journal} {Nucl. Phys. B}\ }\textbf
  {\bibinfo {volume} {160}},\ \bibinfo {pages} {57} (\bibinfo {year}
  {1979})}\BibitemShut {NoStop}%
\bibitem [{\citenamefont {Coleman}(1985)}]{Coleman:1985rnk}%
  \BibitemOpen
  \bibfield  {author} {\bibinfo {author} {\bibfnamefont {S.}~\bibnamefont
  {Coleman}},\ }\href {https://doi.org/10.1017/CBO9780511565045} {\emph
  {\bibinfo {title} {{Aspects of Symmetry}}}}\ (\bibinfo  {publisher}
  {Cambridge University Press},\ \bibinfo {address} {Cambridge, U.K.},\
  \bibinfo {year} {1985})\ Chap.~\bibinfo {chapter} {8}\BibitemShut {NoStop}%
\bibitem [{\citenamefont {Collins}\ and\ \citenamefont
  {Vermaseren}(2016)}]{Collins:2016aya}%
  \BibitemOpen
  \bibfield  {author} {\bibinfo {author} {\bibfnamefont {J.~C.}\ \bibnamefont
  {Collins}}\ and\ \bibinfo {author} {\bibfnamefont {J.~A.~M.}\ \bibnamefont
  {Vermaseren}},\ }\bibfield  {title} {\bibinfo {title} {{Axodraw version 2}},\
  }\href@noop {} {\  (\bibinfo {year} {2016})},\ \Eprint
  {https://arxiv.org/abs/1606.01177} {arXiv:1606.01177 [cs.OH]} \BibitemShut
  {NoStop}%
\end{thebibliography}

%

\end{document}